\documentclass[11pt,a4paper]{article}

\usepackage{jheppub}
\usepackage{array}
\usepackage{amsmath,amssymb,amsfonts,mathtools}
\usepackage{bm}
\usepackage[T1]{fontenc}
\usepackage{graphicx}
\usepackage{booktabs}
\usepackage{caption}
\usepackage{float}
\usepackage{enumitem}
\usepackage{subcaption}
\usepackage{xcolor,color}
\usepackage{tikz}
\usetikzlibrary{positioning}
\usepackage{hyperref}
\usepackage{cleveref}
\usepackage{comment}

\newcommand{\Tr}{\mathrm{Tr}}

\hypersetup{
colorlinks=true, linkcolor=blue!60!black, citecolor=blue!60!black, urlcolor=blue!60!black
}

\renewcommand{\baselinestretch}{1.15}

\definecolor{cardinal}{rgb}{0.6,0,0}
\definecolor{darkgreen}{rgb}{0,0.5,0}

\newcommand{\mdisp}{m_{\mathrm{disp}}}
\newcommand{\E}{\mathbb E}
\newcommand{\Var}{\operatorname{Var}}
\newcommand{\Cov}{\operatorname{Cov}}
\newcommand{\cum}{\operatorname{cum}}
\newcommand{\R}{\mathbb R}
\newcommand{\dd}{\mathrm d}
\newcommand{\refk}{K_{\mathrm{ref}}}
\newcommand{\paperfigure}[2][]{\includegraphics[#1]{#2}}
\hypersetup{pdftitle={Lattice phi-four theory from neural networks},pdfauthor={Vishnu Jejjala and Brandon Robinson}}

\title{Lattice $\bm{\phi^4}$ theory from neural networks}

\author[\dagger,*]{Vishnu Jejjala}
\author[\ddagger]{and Brandon Robinson}

\affiliation[*]{Mandelstam Institute for Theoretical Physics, School of Physics, University of the Witwatersrand, Johannesburg 2050, South Africa}
\affiliation[\dagger]{National Institute for Theoretical and Computational Sciences, Gauteng, South Africa}
\affiliation[\ddagger]{Institute of Physics, University of Amsterdam, Science Park 904,\\ 1098 XH Amsterdam, Netherlands}

\emailAdd{v.jejjala@wits.ac.za}
\emailAdd{b.j.robinson@uva.nl}

\abstract{
We present the first numerical realization of periodic lattice $\phi^4$ theory in neural network field theory, sampling the full Boltzmann measure in parameter space.
In two dimensions, we build fields from fixed spatial patterns with random weights drawn according to the field energy, and prove that every one-to-one linear representation of the interacting theory requires statistically dependent weights.
In four dimensions at $z=3$, where the characteristic field length is one-third of the box width, independent cosine waves sampled from the target spectrum reproduce the propagator exactly, yet give the box average a fourth moment above the Gaussian value at the same variance, while the interacting theory requires it to lie at or below that value.
Changing the mix of wavelengths can correct this fourth moment, but still misses a correlation between the box average and the imbalance of upward and downward fluctuations around it.
On the smallest lattice, the longest waves tend to be weaker when the box average is farther from zero, and matching the measured strength of this link requires about $70$ cosine waves per field.
A second measurement on the same lattice gives extra weight to large box averages by raising each average to the fourth power, and matching it allows at most about $20$ waves per field, so no single wave count fits both measurements.
Across four lattice sizes at matched $z=3$, the estimated upper limit from the fourth moment ranges from $28$ to $31$ for independent neurons drawn from a common distribution and from $21$ to $23$ for cosine waves.
These limits grow only logarithmically with lattice refinement if the interaction weakens as predicted by perturbation theory.
}

\begin{document}
\maketitle

\section{Introduction}
\label{sec:introduction}

Neural network field theory (NNFT) defines a field theory through an architecture and a probability distribution on its parameters~\cite{Halverson:2020trp,Halverson:2021aot,Demirtas:2023fir}.
We ask which connected observables of periodic nearest neighbor lattice $\phi^4$ theory can be reproduced by independent neurons at finite cutoff.
An invertible linear readout provides an exact reference.
One joint draw of the amplitudes gives the field at every site, and their joint law retains both the nearest neighbor couplings and the local quartic interaction.

In this work, we report the first numerical study in NNFT to sample the full Boltzmann measure of periodic lattice $\phi^4$ theory with couplings between nearest neighbors.
We sample the exact readout in two dimensions with Hamiltonian Monte Carlo (HMC) in parameter space.
The four-dimensional benchmark uses field coordinates to measure the connected observables that enter the finite width tests.

For a free scalar field on a periodic lattice, we generate an entire field configuration by drawing the amplitudes of its real Fourier modes independently from Gaussian distributions.
The propagator fixes the variance of each amplitude and thereby determines the full field law.
A local interaction $\lambda\sum_x\phi_x^4$ changes this picture.
The propagator still gives the mean power carried by each mode, but the interaction also determines how the modes fluctuate together.
One might hope to recover independent amplitudes by choosing a different basis.
We show that, on a connected lattice with more than one site, every exact invertible square linear readout of the interacting theory requires statistically dependent amplitudes, even in coordinates where their pairwise covariances vanish.
This is a statement about the equilibrium measure.
In the two-dimensional HMC check, one choice of reference mass gives a lower estimate of the correlation length at $L=32$ than the other five choices.

Independent cosine neurons provide a useful test because we can give them the exact interacting propagator as an input.
Each of the $N$ neurons contributes one wave with a random amplitude and an independent uniform phase.
If the mean-squared amplitude is the same at every frequency, drawing frequencies in proportion to the target power spectrum and fixing the overall normalization reproduces the two-point function at every separation, for any $N$.
Earlier finite width calculations describe the momentum structure of the cosine four-point function and the effect of frequency sampling on the precision of correlator estimates~\cite{Sen:2026finite,Zhang:2026tss}.
Here, we compare with the interacting lattice measure at exactly the same two-point function.
The connected four-point function measures what remains of a four-field average after subtracting the three products of two-point functions that give the Gaussian answer.

The simplest such comparison uses the magnetization $M=V^{-1}\sum_x\phi_x$, the field averaged over the $V$ lattice sites.
At zero source $\langle M\rangle=0$, and a Gaussian variable with the same variance would have fourth moment $3\langle M^2\rangle^2$.
The Binder cumulant~\cite{Binder:1981blocks},
\begin{equation}
 U_4=1-\frac{\langle M^4\rangle}{3\langle M^2\rangle^2}\,,
 \label{eq:intro-binder-cumulant}
\end{equation}
measures the fractional shortfall from this Gaussian value.
We compare four-dimensional boxes at $z=L\mdisp=3$, where $L$ is the number of sites per side and $\mdisp$ is obtained from the second-moment mass using the lattice dispersion relation.
In lattice units, the length $1/\mdisp$ is then one-third of the box width.
Every nonconstant wave averages to zero over the box, so only neurons that draw zero momentum contribute to $M$.
At this value of $z$, the power carried by the eight lowest nonzero momenta already forces the probability of drawing zero momentum below one half.
The resulting fluctuations put $\langle M^4\rangle$ above its Gaussian value at every finite width.
For the ferromagnetic lattice theory, the Lebowitz inequality puts it at or below that value~\cite{Simon:1973yz,Lebowitz:1974ghs}.

One can draw the constant wave more often and compensate by changing its amplitude, preserving the propagator while bringing $U_4$ into agreement at a suitable width.
A different fourth moment shows why this freedom is insufficient.
Write $\psi_x=\phi_x-M$, so that $\sum_x\psi_x^3$ measures the imbalance between upward and downward excursions about the average in a given configuration.
The quartic action contains the term $4\lambda M\sum_x\psi_x^3$, which favors opposite signs for these two quantities.
We prove that $\langle M\sum_x\psi_x^3\rangle<0$ for every $\lambda>0$ on a lattice with at least three sites.
In the cosine ensemble, shifting the phases of the constant waves by $\pi$ reverses $M$ and leaves every $\psi_x$ fixed.
The same mixed moment therefore vanishes for every choice of frequency probabilities.

The simulations expose the mismatch using two quantities with a direct physical interpretation.
One is $U_4$.
The other measures how the power in the longest nonconstant waves varies with $M^2$, the squared box average.
Each cosine neuron contributes to only one frequency class.
Consequently, the covariance of these two powers, divided by the product of their means, is exactly $-1/N$.
At the two simulated masses on the $12^4$ lattice, the measured anticorrelation is weak enough that matching it would require about $70$ waves per configuration.
On those same configurations, matching the measured fourth moment of $M$ allows at most about $20$ waves.
The two requirements are incompatible at all eight simulated mass and volume combinations, before any interpolation to a common $z$.

There is a spatial counterpart to this result.
At a fixed frequency, varying the phase of one neuron explores just two field profiles, a sine and a cosine.
Averaging over frequencies can reproduce a covariance with many independent directions, but fluctuations in the covariance from one frequency draw to the next enter the four-point function.
For example, a common Rayleigh distribution for the amplitudes, independent of frequency, gives an exactly Gaussian field value at each individual site.
If the covariance has rank greater than two, there is nevertheless a pair of distinct sites $x,y$ for which the four-field cumulant $\cum(\phi_x,\phi_x,\phi_y,\phi_y)$ is positive.
For the ferromagnetic target, the Lebowitz inequality requires this same cumulant to be nonpositive~\cite{Simon:1973yz,Lebowitz:1974ghs}.
At fixed covariance and frequency law, we derive sharp bounds on how closely a single amplitude distribution can match Gaussian fourth moments at one site and a separated pair, or across all linear combinations of sites.
Fluctuations in the total squared field amplitude, after normalizing each covariance direction to unit variance, give a test involving all directions at once.

The magnetization also constrains a broader class of networks.
For a sum of $N$ centered, independent and identically distributed contributions, the Binder cumulant obeys $U_4\leq 2/(3N)$.
An independent uniform phase tightens the cosine bound to $U_4\leq 1/(2N)$.
Increasing the width thus limits how large a positive magnetization coupling $g_R=3z^4U_4$ the ensemble can retain.
At matched $z=3$, our measurements on lattices from $12^4$ to $32^4$ give estimated upper limits ranging from about $28$ to $31$ neurons for general independent, identically distributed contributions and from $21$ to $23$ for cosines.
These are necessary conditions for matching this one observable.
If $g_R$ decreases as $1/\log L$ along the perturbative trajectory at fixed $z$, the corresponding width ceilings grow only logarithmically as the lattice is refined~\cite{Weisz:2010xx}.

The organization of this paper is as follows.
Section~\ref{sec:exact-latent} constructs the lattice measure and defines the coupling.
Section~\ref{sec:fourier-sign} derives the Fourier sign obstruction, and Section~\ref{sec:nonlinear} gives the width and spatial bounds.
Section~\ref{subsec:4d-phi4} measures the target coupling and compares estimators.
Section~\ref{sec:triviality} examines four-dimensional triviality, the resulting bound on width, and the correlations that carry the quartic interaction in parameter coordinates.

\section{A neural network realization of the lattice measure}
\label{sec:exact-latent}
\label{sec:nnft-overview}

\subsection{Neural network field theory}

In NNFT, a network with parameters $\theta$ assigns a field value $\phi_\theta(x)$ to each Euclidean spacetime point $x$.
The architecture specifies the map $(x,\theta)\mapsto\phi_\theta(x)$, and a normalized probability measure $\dd P(\theta)$ specifies how the parameters are drawn.
Each draw gives a full field configuration.

The field observables and $n$-point functions are averages over the parameters,
\begin{equation}
 \langle\mathcal O\rangle_P=\int\dd P(\theta)\,\mathcal O[\phi_\theta]\,,\qquad
 G_n(x_1,\ldots,x_n)=\int\dd P(\theta)\prod_{j=1}^n\phi_\theta(x_j)\,.
 \label{eq:nnft-expectations}
\end{equation}
The resulting field law is the pushforward of $P$ by the network map.
Specifying the architecture and the parameter law defines the ensemble without any training step.
A field symmetry can be implemented by a transformation on parameters that induces the desired action on $\phi_\theta$ and preserves $P$.

A useful starting point is a single hidden layer of width $N$ with centered, independent, and identically distributed neuron outputs $Y_a(x)$.
For the normalized field sum
\begin{equation}
 f_N(x)=\frac{1}{\sqrt N}\sum_{a=1}^N Y_a(x)\,,
 \label{eq:nnft-feature-sum}
\end{equation}
the covariance is $C(x,y)=\E[Y_1(x)Y_1(y)]$ at every width.
For a fixed neuron law with finite second moments, the multivariate central limit theorem makes the field values at any finite set of points jointly Gaussian as $N\to\infty$~\cite{Neal:1996bayesian,Lee:2017qzq,Yaida:2019sjo}.
The limiting field obeys Wick's theorem and is specified by $C$.

Random Fourier features let us prescribe the covariance~\cite{Rahimi:2007features,Sutherland:2015rff}.
On a periodic lattice, take $Y_a(x)=c_a\cos(k_a\cdot x+b_a)$, with $k_a$ drawn from a probability law $\rho$ on the lattice momenta and $b_a$ uniform on $[0,2\pi)$ and independent of $(c_a,k_a)$.
The phase average gives
\begin{equation}
 C(x,y)=\frac12\sum_k \rho(k)\,\E[c_a^2\mid k_a=k]\cos\!\big(k\cdot(x-y)\big)\,.
 \label{eq:nnft-fourier-covariance}
\end{equation}
Choosing the spectral weights $\rho(k)\E[c_a^2\mid k_a=k]$ therefore lets us match a translation invariant scalar covariance, including the free lattice propagator.

An independent sum at finite width can have connected $n$-point functions for $n>2$.
For a fixed neuron law with finite moments of the relevant order, cumulant additivity makes these contributions scale as $N^{1-n/2}$.
One can also change the joint parameter measure to encode interactions.
For example, reweighting a reference parameter measure by $e^{-\Delta S[\phi_\theta]}$ and renormalizing adds $\Delta S$ to the induced field action and can correlate parameters that were independent in the reference ensemble.
At fixed lattice spacing and volume, the full Boltzmann measure gives a test of whether either construction reproduces the prescribed interactions along with the two-point function.

Early work on NNFT showed how symmetries of the parameter distribution act on the field~\cite{Maiti:2021fpy} and formulated renormalization for network ensembles~\cite{Erbin:2021kqf}.
Schwinger--Dyson equations and Ward identities in parameter space give access to quantum anomalies, including the scale anomaly in massless four-dimensional $\phi^4$ theory~\cite{Ferko:2026kkm}.
Neural representations have been constructed for Euclidean quantum mechanics~\cite{Ferko:2025ogz} and for general probability measures on fields, with the Liouville three-point function as a numerical example~\cite{Ferko:2026axm}.

Conformal constructions give scalar and spinning correlators~\cite{Halverson:2024axc,Dogra:2026hfa}, the Virasoro algebra~\cite{Robinson:2025ybg}, conformal defects~\cite{Capuozzo:2025ozt}, and a prescription for extracting the operator algebra~\cite{Leutheusser:2026icx}.
Level-rank duality relates the charged sectors of fermionic neural realizations of Wess--Zumino--Witten models~\cite{Capuozzo:2026lss}.
Tensor weights can reproduce fermionic Wick contractions~\cite{Huang:2025ipy}, while Grassmann parameters give fermionic and supersymmetric field theories~\cite{Frank:2025zuk}.
Neural worldsheet fields reproduce bosonic string amplitudes~\cite{Frank:2026bui} and describe excited strings and D-branes~\cite{Ageev:2026ofv}.

For scalar fields, Demirtas et al.\ obtain UV-regulated continuum $\phi^4$ theory by deforming the parameter law at infinite width~\cite{Demirtas:2023fir}.
Frank constructs $\phi^4_2$ in a finite physical volume by organizing neurons into momentum shells and taking the ultraviolet limit and the limit of infinite width~\cite{Frank:2026phi4}.
Reference~\cite{Ferko:2026ken} studies the Berezinskii--Kosterlitz--Thouless transition in a continuum theory in the universality class of the two-dimensional XY model, using Fourier spin waves and a gas of vortices.
The same construction extends to compact bosons with momentum and winding sectors~\cite{Ferko:2026ken,Ferko:2026ukw}.
Independent work on finite width continuum NNFT gives two precedents for the Fourier calculation. Sen and Vaidya derive the opposite-pair structure of the connected four-point function for independent cosine neurons and study the cutoff dependence of perturbation theory~\cite{Sen:2026finite}. Zhang computes the balanced-phase moments and identifies the propagator-weighted frequency law with constant amplitudes as optimal for controlling free-field noise within his family of spectra~\cite{Zhang:2026tss}. We use those moment structures to test matching to an interacting Gibbs measure at fixed lattice spacing and volume.
Reflection positivity and clustering also constrain which continuum correlators a network can realize~\cite{Ferko:2026luj,Harvey:2026iqd}.

Other connections between lattice $\phi^4$ theory and machine learning use the site fields in different ways.
Bachtis, Aarts, and Lucini identify the two-dimensional Euclidean lattice measure as a Markov random field and derive a Boltzmann machine with continuous variables~\cite{Bachtis:2021mrf}.
Hashimoto, Hirono, Maeda, and Totsuka-Yoshinaka discretize time and express a $1+1$-dimensional scalar transition amplitude in the weights of a ReLU network, with one output per spatial site~\cite{Hashimoto:2024aga}.
They use the weight $e^{iS}$ in real time and evaluate the quartic interaction at temporal midpoints.
Jefferson and Ramakrishnan use network depth as a lattice coordinate and weight matrices as gauge links to compute how the variance propagates through the layers~\cite{Jefferson:2026lattice}.
In the ensemble studied here the input is a Euclidean lattice site, and the parameter distribution induces the positive Gibbs measure with a quartic interaction at each site.

In earlier lattice work, Halliday and Sur\'anyi simulated two-dimensional $\phi^4$ theory by Metropolis updates of the coefficients in a complete wavelet basis~\cite{Halliday:1994wavelet}. Trivializing maps and normalizing flows transport simple base variables through a nonlinear map, with exact correction available for an approximate transport~\cite{Luscher:2009eq,Albergo:2019eim,DelDebbio:2021flows}. Albandea et al.\ use a trained invertible flow to run HMC with the transformed action for two-dimensional lattice $\phi^4$ theory~\cite{Albandea:2023flows}. In the present NNFT construction the lattice coordinate is the network input, the feature profiles are fixed, and the amplitudes have the joint density required to induce the target measure.

\subsection{The exact correlated readout}

Let $\Lambda$ be a lattice with $V$ sites, let $\refk$ be a real symmetric positive definite matrix, and define the readout
\begin{equation}
 \phi=A\theta\,,\qquad A=\refk^{-1/2}\,,\qquad \theta\in\R^V\,.
 \label{eq:readout}
\end{equation}
For a measurable action with $0<Z=\int_{\R^V}\dd^V\phi\, e^{-S(\phi)}<\infty$, set
\begin{equation}
 p_\Theta(\theta)=\frac{|\det A|}{Z}e^{-S(A\theta)}\,.
 \label{eq:parameter-law}
\end{equation}
The invertible readout sends the joint distribution of the $V$ amplitudes to the full field measure. For every integrable observable $O$, the change of variables gives
\begin{equation}
 \int \dd^V\theta\, O(A\theta)p_\Theta(\theta)
 =\frac1Z\int \dd^V\phi\, O(\phi)e^{-S(\phi)}\,.
 \label{eq:exact-expectation}
\end{equation}
Writing $S(\phi)=\frac12\phi^T\refk\phi+\Delta S(\phi)$ makes the parameter action $\frac12\theta^T\theta+\Delta S(A\theta)$ explicit.
With $\Delta S=0$, standard Gaussian parameters produce covariance $AA^T=\refk^{-1}$.
An interaction in $\Delta S$ generally correlates the parameters. Ageev, Ageeva, and Bernakevich use a related quartic deformation of the output-weight density for a regulated field on Euclidean AdS~\cite{Ageev:2026adsnnft}.

\begin{figure}[t]
\centering
\paperfigure[width=.96\linewidth]{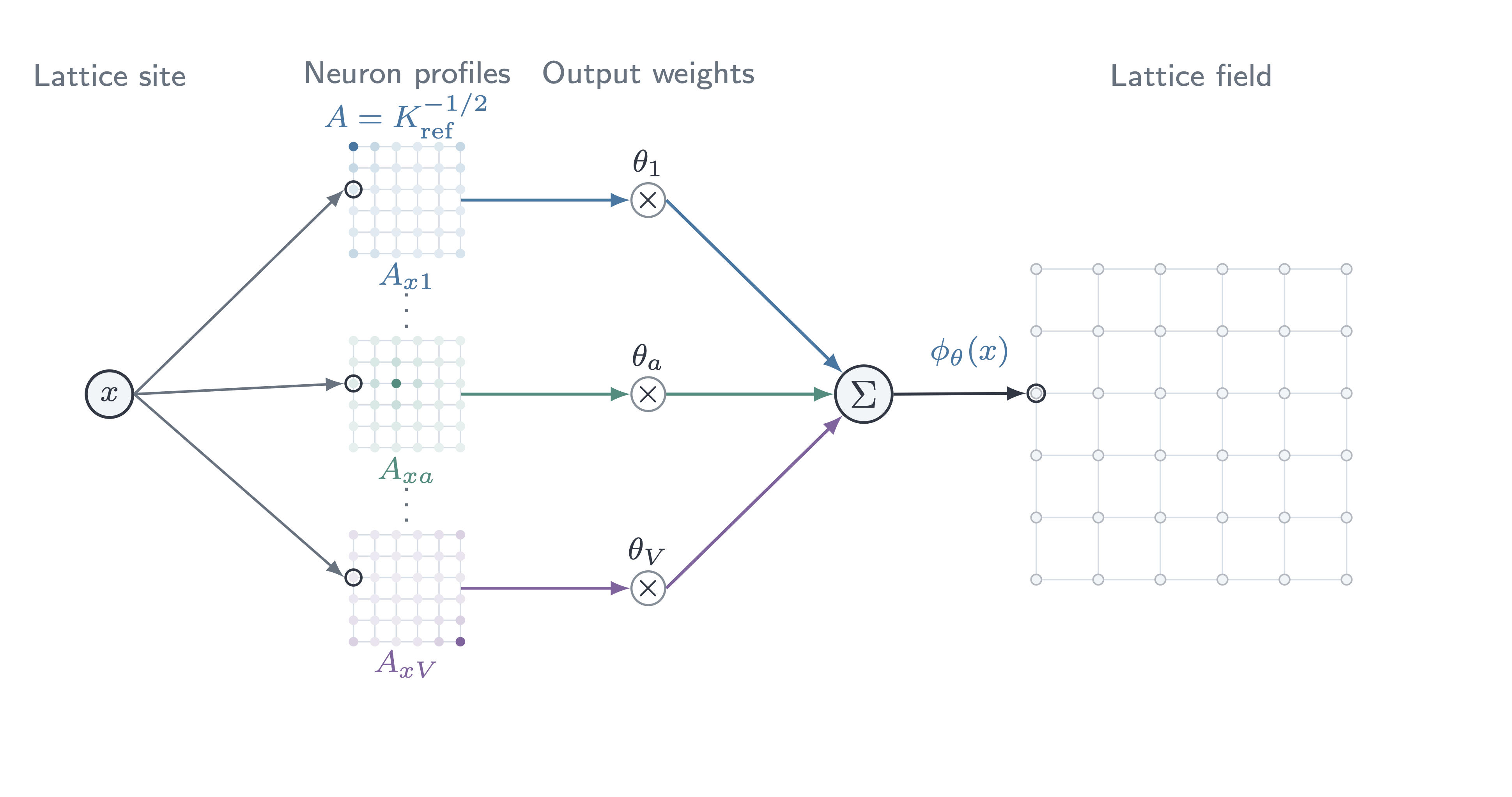}
\caption{The input site $x$ selects one row of the fixed feature matrix $A$.
A single joint draw of the amplitudes $\theta_a$ gives the entire field $\phi_\theta(x)=\sum_{a=1}^VA_{xa}\theta_a$.
The quartic interaction couples amplitudes whose feature profiles overlap at a site.}
\label{fig:lattice-neuron-sketch}
\end{figure}

In lattice units, the scalar target at zero source is
\begin{equation}
 S(\phi)=\sum_{x\in\Lambda}\left[
 \frac12\sum_{\mu=1}^{d}(\phi_{x+\hat\mu}-\phi_x)^2
 +\frac{m_0^2}{2}\phi_x^2+\lambda\phi_x^4\right]\,,
 \qquad \lambda>0\,.
 \label{eq:lattice-phi4-action}
\end{equation}
Its canonical quartic coefficient is $g_0=24\lambda$.
The positive quartic term makes the finite volume measure integrable for any real $m_0^2$.
The columns of $A$ are the fixed feature profiles of the network in Figure~\ref{fig:lattice-neuron-sketch}. At $A=I$ the readout is $\phi_\theta(x)=\theta_x$, and Eq.~\eqref{eq:parameter-law} is the ordinary joint Gibbs density of the site values. A Gibbs sampler can update one site at a time by drawing from its conditional law, which depends on the neighboring values. Ferko, Halverson, and Mutchler give a general pointwise representation and evaluate the Liouville three-point function numerically~\cite{Ferko:2026axm}. Harvey discusses lattice measures as examples of representability under the universality definition~\cite{Harvey:2026iqd}.

When $\refk$ is translation invariant, choose a real orthogonal Fourier matrix $F$ and write $F^T\refk F=D$ with diagonal $D$. In the rotated amplitudes $\eta=F^T\theta$, the readout is $\phi=FD^{-1/2}\eta$. Its profiles are fixed sine and cosine modes, including the constant and any self-conjugate modes. The canonical momentum transformation $\boldsymbol\pi_\theta=A^T\boldsymbol\pi_\phi$ maps unit-mass HMC in $\theta$ to field-space HMC with mass matrix $K_{\rm ref}$, giving Fourier acceleration for a translation-invariant kernel~\cite{Batrouni:1985jn,Duane:1987de}. Appendix~\ref{app:auxiliary-checks} gives the transformed Hamiltonian and the reference-kernel scan at fixed target action.

The local quartic interaction makes the need for parameter correlations particularly transparent. For any invertible real $V\times V$ matrix $A$, the parameter action contains $\lambda\sum_x(\sum_i A_{xi}\theta_i)^4$. A product density would make $S(A\theta)$ a sum of single-amplitude potentials, forcing the mixed fourth derivative to vanish for $i\ne j$. The action gives
\begin{equation}
 \frac{\partial^4 S(A\theta)}{\partial\theta_i^2\,\partial\theta_j^2}
 =24\lambda\sum_x A_{xi}^2 A_{xj}^2\,.
 \label{eq:quartic-product-test}
\end{equation}
Every term on the right is nonnegative, so distinct columns would have disjoint site support.
Invertibility then forces exactly one nonzero entry in each row and column.
Such a readout only permutes and rescales the sites, leaving a nonzero mixed quadratic term on each bond between distinct nearest neighbors.
Thus on a connected lattice with more than one site, the amplitudes of every exact invertible square linear readout are statistically dependent. This holds in particular in whitened coordinates, where the amplitude covariance is the identity. Section~\ref{sec:triviality} relates the joint amplitude cumulants in those coordinates to the measured magnetization coupling.

\subsection{Mass and magnetization coupling}

We use $\E$ and $\langle\cdot\rangle$ for expectations, $\kappa_r$ for scalar cumulants, and $\cum$ for joint cumulants. On a periodic $L^d$ lattice in lattice units, let $p_\alpha=2\pi n_\alpha/L$, with $n_\alpha$ taken modulo $L$. The unitary transform and lattice momentum are
\begin{align}
 \widetilde\phi_p&=V^{-1/2}\sum_xe^{-ip\cdot x}\phi_x,\qquad \phi_x=V^{-1/2}\sum_pe^{ip\cdot x}\widetilde\phi_p,\label{eq:fourier-convention}\\
 \widehat p^2&=4\sum_{\alpha=1}^d\sin^2(p_\alpha/2).\label{eq:lattice-phat}
\end{align}
The field has mean zero by $\mathbb Z_2$ symmetry, so $G(p)=\langle|\widetilde\phi_p|^2\rangle$. For $M=V^{-1}\sum_x\phi_x$, this gives $G(0)=V\langle M^2\rangle$.

For the four-dimensional benchmark we use the mass definition
\begin{equation}
 \mu^2=\frac{\widehat p_{\min}^2}{G(0)/G(p_{\min})-1}\,,
 \qquad \widehat p_{\min}^2=4\sin^2(\pi/L)\,,
 \qquad \mdisp=2\operatorname{arsinh}(\mu/2)\,.
 \label{eq:4d-mass-scheme}
\end{equation}
Here $G(p_{\min})$ is averaged over the equivalent lowest lattice momenta.
For a free scalar, the lattice dispersion relation converts the second moment mass into the energy at zero spatial momentum.
We use this conversion to define $\mdisp$ in the interacting theory.
The finite volume scheme holds $z=L\mdisp$ fixed and defines the magnetization coupling in terms of the Binder cumulant~\cite{Binder:1981blocks},
\begin{equation}
 g_R(L,z)=-z^4\frac{\kappa_4(M)}{\kappa_2(M)^2}
 =3z^4U_4\,,
 \qquad U_4=1-\frac{\langle M^4\rangle}{3\langle M^2\rangle^2}\,.
 \label{eq:4d-coupling-corrected}
\end{equation}

For the numerical estimate of $g_R$, we can average over the uniform mode while holding the nonzero modes fixed. To do so, write $\phi_x=u+\psi_x$, where $u=M$ and $\sum_x\psi_x=0$. At fixed $\psi$ the uniform mode has the density
\begin{align}
 p(u\mid\psi)&\propto
 e^{-\lambda Vu^4-b(\psi)u^2-c(\psi)u}\,,\nonumber\\
 b(\psi)&=\frac{m_0^2V}{2}+6\lambda\sum_x\psi_x^2\,,
 \qquad c(\psi)=4\lambda\sum_x\psi_x^3\,.
 \label{eq:4d-conditional-uniform-mode}
\end{align}
This density is normalizable for every real $b$ and $c$.
Conditional moments are averaged over backgrounds before forming the connected subtraction and mass matched coupling.
Section~\ref{sec:production-measurement} uses these moments to measure the coupling.
Appendix~\ref{app:benchmark-updates} gives the production transition kernel.

\section{The sign of the magnetization coupling}
\label{sec:fourier-sign}
\label{subsec:fourier-obstruction}

The exact readout supplies the interacting Gibbs measure as a reference. An independent cosine sum can reproduce its covariance at any width. We use the magnetization coupling to test whether that sum also reproduces the connected fourth moment of the uniform mode.

Consider a periodic $L^4$ lattice with $L\ge3$ and let $G(p)>0$ be the Fourier eigenvalues of the target covariance $C$, which is real and invariant under translations.
Draw $N$ independent and identically distributed (i.i.d.) neurons and form
\[
 f_N(x)=N^{-1/2}\sum_{j=1}^N\sigma_c c_j\cos(k_j\cdot x+b_j).
\]
In the direct Fourier ensemble each frequency is drawn from the normalized target spectrum. The real amplitude may depend on frequency, with $\E[c^2\mid k]=1$ and a finite fourth moment at every $k$. The phase $b$ is uniform on $[0,2\pi)$ and independent of $(k,c)$. Set
\begin{equation}
 \mathbb P(k=p)=\frac{G(p)}{\sum_qG(q)},\qquad
 \sigma_c^2=\frac2V\sum_qG(q),\qquad p_0=\mathbb P(k=0).
 \label{eq:app-direct-fourier-law}
\end{equation}
Phase averaging gives $\E[f_N(x)f_N(y)]=V^{-1}\sum_pG(p)\cos[p\cdot(x-y)]=C(x,y)$ at every width.
In particular, the ensemble and the target have the same $z=L\mdisp$.

Fourier orthogonality leaves only the zero-frequency neurons in the spatial average. Let $q_{4,0}=\E[c^4\mid k=0]$. The magnetization of a single neuron is $m=\sigma_c c\cos b\,\boldsymbol1_{\{k=0\}}$, with second and fourth moments $p_0\sigma_c^2/2$ and $3p_0\sigma_c^4q_{4,0}/8$. For the magnetization $M_{\rm cos}$ of the normalized sum this gives
\begin{equation}
 \rho_M\equiv\frac{1}{p_0}=\frac{\sum_pG(p)}{G(0)},\qquad
 \gamma_{4,N}^{\rm mag}\equiv\frac{\kappa_4(M_{\rm cos})}{\kappa_2(M_{\rm cos})^2}
 =\frac3N\left(\frac{q_{4,0}}{2p_0}-1\right).
 \label{eq:app-fourier-zero-mode-law}
\end{equation}
Since $q_{4,0}\ge1$, a positive coupling requires $p_0>1/2$. The mass condition in finite volume and the contribution of the lowest momentum shell already bound this probability.
The eight momenta $\pm(2\pi/L)\hat e_\alpha$ on the first shell are distinct.
Their total contribution and the positivity of the remaining eigenvalues give
\begin{equation}
 \frac{1}{p_0}\ge1+8\frac{G(p_{\min})}{G(0)}
 =1+\frac{8\sinh^2[z/(2L)]}{\sinh^2[z/(2L)]+\sin^2(\pi/L)}
 \ge1+\frac{8z^2}{z^2+4\pi^2}.
 \label{eq:app-fourier-threshold}
\end{equation}
The last inequality uses $\sinh t\ge t$ and $\sin t\le t$ for the arguments in this expression.
Thus $z>2\pi/\sqrt7$ suffices to force $p_0<1/2$.
In particular, at $z=3$,
\begin{equation}
 N\gamma_{4,N}^{\rm mag}\ge\frac32\left(\frac{72}{9+4\pi^2}-1\right)>0.
 \label{eq:fourier-mass-sign-obstruction}
\end{equation}
For the target, expanding the kinetic term in~\eqref{eq:lattice-phi4-action} gives nonnegative ferromagnetic bonds and, at each site, an even weight proportional to $\exp[-\lambda\phi^4-(4+m_0^2/2)\phi^2]$.
The Simon--Griffiths construction and the Lebowitz inequality give a nonpositive connected four-point function at any four sites~\cite{Simon:1973yz,Lebowitz:1974ghs,Aizenman:2019yuo}.
Summation against four nonnegative magnetization weights preserves this sign.
Hence
\begin{equation}
 g_R^{\rm cos}=-z^4\gamma_{4,N}^{\rm mag}<0\le g_R^{\rm target}\,,\qquad z>2\pi/\sqrt7\, .
 \label{eq:target-cosine-incompatibility}
\end{equation}
The first momentum shell suffices to fix the sign throughout this mass range, even if the amplitude law varies with width.

The direct allocation is the lattice counterpart of Zhang's $\alpha=0$ choice, which minimizes the leading contribution at finite width to the noise in free field correlators within his family of spectra and amplitudes~\cite{Zhang:2026tss}.
Zhang introduces interactions by reweighting the free ensemble with the interaction action, which makes the neurons dependent. In the continuum cutoff calculation of Sen and Vaidya, the inferred interaction at zero external momenta contains a positive cutoff-enhanced contribution~\cite[eq.~(21)]{Sen:2026finite}.
Equation~\eqref{eq:target-cosine-incompatibility} gives a sign criterion for the independent ensemble at fixed lattice mass condition $z$ and compares it with the interacting Gibbs measure at that same condition.

Rescaling the amplitude at each frequency lets us change how often the zero mode is drawn while keeping the covariance fixed. Let $p(k)>0$ be any symmetric probability on the Brillouin zone. At fixed $k$ draw a real $c_k$ with unit second moment and finite fourth moment, and keep $b$ uniform and independent of $(k,c_k)$. The readout for each neuron
\begin{equation}
 Y(x)=\sqrt{\frac{2G(k)}{Vp(k)}}\,c_k\cos(k\cdot x+b)
 \label{eq:importance-cosine-readout}
\end{equation}
preserves $C$ while assigning probability $p(0)$ to the uniform mode.
With $\widetilde q_0=\E[c_k^4\mid k=0]$,
\begin{equation}
 \gamma_{4,N}^{\rm mag}=\frac3N\left(\frac{\widetilde q_0}{2p(0)}-1\right).
 \label{eq:importance-magnetization-law}
\end{equation}
For example, take $c_k^2=1$, assign $p(0)=0.9$, and distribute the remaining probability in proportion to $G(k)$ over the nonzero modes.
At $z=3$ this gives $g_R=108/N$.
At $N=20$ the result $5.4$ lies within the range of the lattice measurements.
A draw at this width contains, on average, eighteen uniform features and two nonconstant waves.
More generally $p(0)=[2(1-Ng_R/(3z^4))]^{-1}$ matches any specified $0<g_R<3z^4/(2N)$ with positive probability left for the other modes.

The magnetization law still has an atom. With probability $[1-p(0)]^N$ every neuron misses the zero mode and $M_{\rm cos}=0$ exactly. The hyperplane $M=0$ has zero measure under the positive Gibbs density. For $2N<V$ every possible frequency draw spans at most $2N$ real Fourier directions. The union of these finitely many proper subspaces has zero Gibbs probability.

\subsection{Mode classes and the local quartic vertex}
\label{subsec:mode-selection}

Matching the Binder cumulant constrains the uniform mode. To test the same allocation on oscillating projections, group momenta into classes $[p]=\{p,-p\}$, counting each self-conjugate mode once, and write $P_{[p]}=\sum_{k\in[p]}p(k)$.
Each neuron contributes to $X_p=\sum_x\cos(p\cdot x)f_N(x)$ only in its own class.
Conditional on drawing $[p]$, its projected contribution has the form $R_p\cos b$.
Set $\widetilde q_{[p]}=\E[R_p^4\mid[p]]/\E[R_p^2\mid[p]]^2\ge1$, where the conditional moments are over draws in this class.
The projection normalization cancels, including for self-conjugate modes.
Thus
\begin{equation}
 \gamma_{4,N}^{[p]}\equiv\frac{\kappa_4(X_p)}{\Var(X_p)^2}
 =\frac3N\left(\frac{\widetilde q_{[p]}}{2P_{[p]}}-1\right).
 \label{eq:mode-class-cumulant}
\end{equation}
A negative fourth cumulant requires $P_{[p]}>1/2$, which at most one class can satisfy.
In a massive Gaussian theory perturbed by $\lambda\sum_y\phi_y^4$, the leading connected contribution comes from four external propagators attached to one local vertex.
On a fixed finite lattice,
\begin{equation}
 \kappa_4(X_p)=-24\lambda G_{\rm free}(p)^4\sum_y\cos^4(p\cdot y)+O(\lambda^2).
 \label{eq:target-perturbative-mode-cumulant}
\end{equation}
The coefficient is strictly negative in every real cosine mode.
Consequently no frequency allocation matches these real-mode cumulants at sufficiently small positive $\lambda$.

Write $\widetilde f_p=V^{-1/2}\sum_xe^{-ip\cdot x}f_N(x)$. Each neuron has Fourier support in a single class. When the class contains two distinct momenta, the phase average of a fourth moment requires two factors of $e^{ib}$ and two of $e^{-ib}$. A self-conjugate momentum is its own opposite modulo a reciprocal lattice vector. The covariance products also pair opposite momenta, so the connected four-point function is supported on quartets that can be grouped into two opposite pairs.

For distinct classes $[p]\ne[q]$, the joint fourth moment of one neuron vanishes and exactly one covariance product survives. Cumulant additivity gives
\begin{equation}
 \cum(\widetilde f_p,\widetilde f_{-p},\widetilde f_q,\widetilde f_{-q})
 =-\frac{G(p)G(q)}{N}.
 \label{eq:pairwise-mode-selection}
\end{equation}
A local vertex gives $-(24\lambda/V)\,\delta_{\sum_i p_i,0}\prod_i G_{\rm free}(p_i)+O(\lambda^2)$ in the unitary Fourier convention, with momentum conservation understood modulo reciprocal lattice vectors. Its leading term has support on every momentum-conserving quartet. Sen and Vaidya found the paired kinematics and the negative product of propagators for distinct opposite pairs in their continuum cutoff ensemble~\cite[eq.~(18)]{Sen:2026finite}.

The conditional law~\eqref{eq:4d-conditional-uniform-mode} gives a test at any $\lambda>0$. Let $S_3(\psi)=\sum_x\psi_x^3$ for the zero-sum field $\psi_x=\phi_x-M$. Pairing $u$ and $-u$ leaves a factor of $-\sinh[4\lambda u S_3(\psi)]$ in the numerator of the conditional mean for $u>0$, so $\E[u\mid\psi]$ has the opposite sign to $S_3(\psi)$ whenever $S_3(\psi)\ne0$. On a lattice with at least three sites, $S_3$ is nonzero on an open subset of the zero-sum subspace, which has positive Gibbs probability. Translation invariance gives $\E[M\psi_x]=0$, so the resulting mixed moment is a sum of connected fourth cumulants,
\begin{equation}
 \left\langle M S_3(\psi)\right\rangle
 =\sum_x\cum(M,\psi_x,\psi_x,\psi_x)<0\,.
 \label{eq:uniform-background-obstruction}
\end{equation}
For independent cosine neurons, shifting the phases of the zero-frequency neurons by $\pi$ preserves the parameter law, reverses $M$, and fixes every $\psi_x$. Their mixed moment therefore vanishes for any frequency allocation and conditional amplitude law with independent uniform phases. In Fourier space the Gibbs sum involves one zero momentum and three nonzero momenta, so at least one connected quartet outside the opposite-pair support is required.
The opposite-pair sector supplies a test using two measured observables. For either field let $q_{\min}$ be the average Fourier power over the four positive-axis momenta on the first shell, and define the normalized covariance of this power with $M^2$,
\begin{equation}
 \mathcal C_{0,\min}=\frac{\E[M^2q_{\min}]}{\E[M^2]\E[q_{\min}]}-1\,.
 \label{eq:mixed-power-covariance}
\end{equation}
The zero mode has vanishing covariance with each first-shell mode by translation invariance. Equation~\eqref{eq:pairwise-mode-selection} therefore gives $\mathcal C_{0,\min}=-1/N$ for every allocation and conditional amplitude law in~\eqref{eq:importance-cosine-readout}. The uniform-phase Binder bound from~\eqref{eq:triviality-cosine-bound} gives the joint condition
\begin{equation}
 \mathcal C_{0,\min}+2U_4\le 0\,.
 \label{eq:mixed-power-obstruction}
\end{equation}

In the Gibbs target the local vertex attaches a propagator to each external leg. The leading contributions to the two normalized observables give $\mathcal C_{0,\min}=-3U_4\,G_{\rm free}(p_{\min})/G_{\rm free}(0)+O(\lambda^2)$. For the mass range around $z=3$ the first-shell propagator is much smaller than its zero-mode value, so the leading anticorrelation is too weak to satisfy~\eqref{eq:mixed-power-obstruction}. Section~\ref{subsec:4d-phi4} tests this inequality at the simulation coupling.
\section{Width bounds and spatial four-point functions}
\label{sec:nonlinear}
\label{sec:finitewidth}

The Fourier sign test uses the frequency allocation fixed by the target propagator. For independent, identically distributed neurons, a positive target coupling also limits the width of an additive readout. For cosine features, the rank of a single neuron's conditional covariance limits which spatial fourth moments can be matched at fixed field covariance.

\subsection{Bounds for additive readouts}
\label{subsec:width-additive}

Let $Y_j(x)$ be the field contributed by neuron $j$ at site $x$, and let $f_N(x)=N^{-1/2}\sum_{j=1}^N Y_j(x)$. For real weights $w_x$, write $m_j=\sum_x w_xY_j(x)$ and $M_N=N^{-1/2}\sum_{j=1}^N m_j$, with $w_x=1/V$ for the magnetization. Assume the $m_j$ are i.i.d., centered, and have nonzero variance and a finite fourth moment. The common law may change with width and cutoff. At each width, cumulant additivity gives
\begin{equation}
 \frac{\kappa_4(M_N)}{\kappa_2(M_N)^2}
 =\frac1N\left(\frac{\E[m_1^4]}{\E[m_1^2]^2}-3\right)
 \ge-\frac2N\,,
 \label{eq:triviality-iid-kurtosis}
\end{equation}
and the magnetization coupling at fixed $z$ satisfies, whenever $g_R\ge0$,
\begin{equation}
 0\le g_R\le\frac{2z^4}{N}\,.
 \label{eq:triviality-iid-bound}
\end{equation}

The lower bound in~\eqref{eq:triviality-iid-kurtosis} follows from $\E m_1^4\ge(\E m_1^2)^2$ and is sharp for a symmetric two-point law. To match a positive target coupling at the same $z$, the width must satisfy $N\le 2z^4/g_R^{\rm target}$. Exact reproduction of the scalar law would require $\sqrt N M$ to be the convolution of $N$ copies of the same neuron law. Matching the complete field imposes this condition jointly on its projections.

A uniform phase tightens the bound for an i.i.d.\ cosine ensemble. The contribution of a neuron to any real projection has the law of $D\cos b$, where $D\ge0$ depends on frequency and amplitude and $b$ is uniform independently of $D$. The fourth moment divided by the squared second moment is $(3/2)\E[D^4]/\E[D^2]^2\ge3/2$. A nonnegative magnetization coupling consequently satisfies
\begin{equation}
 0\le g_R^{\rm cos}\le\frac{3z^4}{2N}\,.
 \label{eq:triviality-cosine-bound}
\end{equation}
At the same $z$, matching a positive target coupling now requires $N\le 3z^4/(2g_R^{\rm target})$. The bound also holds when the amplitude depends on frequency, and equality requires constant $D^2$ in the relevant projection. For the direct ensemble, Eq.~\eqref{eq:app-fourier-zero-mode-law} gives the additional dependence on the frequency law.

For independent contributions with variances $v_j$, adding their cumulants gives $\kappa_4(M_N)/\kappa_2(M_N)^2\ge-2/N_{\rm eff}$ with $N_{\rm eff}=(\sum_jv_j)^2/\sum_jv_j^2$.
Concentrating the observable variance on a few neurons can keep $N_{\rm eff}$ bounded at arbitrarily large nominal width.
A product distribution on the inputs of a nonlinear field map likewise permits interactions.
Equations~\eqref{eq:triviality-iid-bound} and~\eqref{eq:triviality-cosine-bound} apply to the additive readouts specified above.

The general additive bound also applies when the final neurons share earlier layers, provided their projected contributions are i.i.d.\ and centered conditional on those layers. Let $\mathcal F$ denote the information in the shared layers, assume finite unconditional fourth moments, and write $\sigma_{\mathcal F}^2=\E[m_1^2\mid\mathcal F]$. The law of total cumulance gives
\begin{align}
 \kappa_4(M_N)
 &=3\Var(\sigma_{\mathcal F}^2)
 +\frac1N\E\!\left[\E[m_1^4\mid\mathcal F]-3\sigma_{\mathcal F}^4\right]\nonumber\\
 &\ge\left(3-\frac2N\right)\Var(\sigma_{\mathcal F}^2)
 -\frac2N\kappa_2(M_N)^2\,.
 \label{eq:conditional-iid-width-bound}
\end{align}
Here $\E[m_1^4\mid\mathcal F]\ge\sigma_{\mathcal F}^4$ and $\kappa_2(M_N)=\E\sigma_{\mathcal F}^2$.
The nonnegative variance term strengthens the general ceiling.
For example, take the final feature rows to be i.i.d.\ conditional on the preceding layers and the centered output weights to be i.i.d.\ and independent of both the rows and the preceding layers.
A nonlinear operation applied after summation changes the observable to which the cumulants belong.

\subsection{Coincident and separated cumulants of cosine fields}
\label{subsec:random-feature-nngp}

The width bounds constrain individual projections of the field. The spatial cumulants test what one amplitude law can match at coincident and separated sites while the covariance is held fixed. Consider a finite set of sites with embedding $e(x)\in\mathbb R^{d_e}$. Let $c,k,b$ be mutually independent, with $\E c^2=1$, $q_4=\E c^4<\infty$, and $b$ uniform on $[0,2\pi)$. Independent copies define
\begin{equation}
 f_N(x)=\frac1{\sqrt N}\sum_{j=1}^NY_j(x)\,,
 \qquad
 Y_j(x)=\sigma_c c_j\cos\!\left(k_j\cdot e(x)+b_j\right)\,.
 \label{eq:cosine-architecture}
\end{equation}
Write $C_0=\sigma_c^2/2$ and $\boldsymbol\delta=e(x)-e(y)$.
Integrating the phase gives
\begin{equation}
 C(x,y)=\E[f_N(x)f_N(y)]
 =\frac{\sigma_c^2}{2}R(e(x)-e(y))\,,
 \qquad R(\boldsymbol\delta)=\E_k\cos(k\cdot\boldsymbol\delta)\,.
 \label{eq:cosine-covariance}
\end{equation}
Cumulants of any existing order $r$ satisfy
\begin{equation}
 \cum(f_N(x_1),\ldots,f_N(x_r))
 =N^{1-r/2}\cum(Y(x_1),\ldots,Y(x_r))\,.
 \label{eq:exact-width-cumulants}
\end{equation}
The covariance is thus fixed at each width while the fourth moment of $c$ changes the four-point function.
Averaging powers of one uniform phase gives
\begin{align}
 N\kappa_4(f_N(x))
 &=\frac{3\sigma_c^4}{8}(q_4-2)\,,
 \label{eq:quartic-moments}\\
 N^2\kappa_6(f_N(x))
 &=\frac{5\sigma_c^6}{16}\bigl(\E[c^6]-9q_4+12\bigr)\,.
 \label{eq:sextic-moments}
\end{align}
The second identity assumes $\E c^6<\infty$.
For two sites the same integral yields
\begin{align}
 \kappa_{2,2}(x,y)
 &\equiv\E[f_N(x)^2f_N(y)^2]-C(x,x)C(y,y)-2C(x,y)^2\nonumber\\
 &=\frac{\sigma_c^4}{8N}
 \left[q_4\bigl(2+R(2\boldsymbol\delta)\bigr)-2-4R(\boldsymbol\delta)^2\right]\,.
 \label{eq:spatial-kappa22}
\end{align}
The width expansion of connected correlators was studied in~\cite{Yaida:2019sjo}, with explicit cosine calculations in~\cite{Halverson:2021aot,Demirtas:2023fir,Lu:2023finite}.
Zhang's cosine moments already include the normalized amplitude moments and the sum over balanced phase assignments~\cite[eq.~(12)]{Zhang:2026tss}.
At fixed covariance and frequency law, the explicit dependence on $q_4$ in Eq.~\eqref{eq:spatial-kappa22} allows the amplitude optimization below.

\begin{figure}[t]
\centering
\input{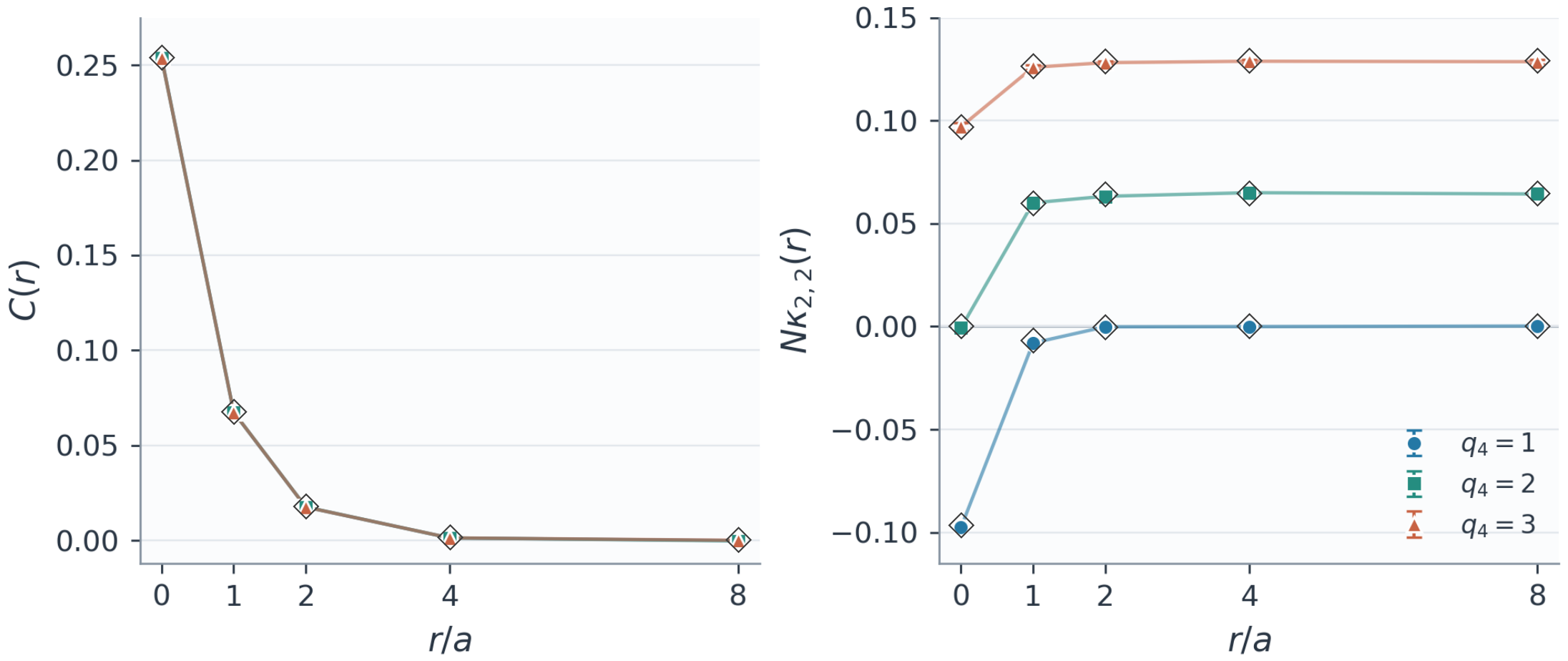}
\caption{Covariance $C(r)$ (left) and scaled connected cumulant $N\kappa_{2,2}(r)$ (right) for independent cosine neurons at $N=16$ on the periodic $16^2$ lattice.
The horizontal coordinate $r/a$ counts lattice spacings along one axis.
Open diamonds mark the exact predictions of~\eqref{eq:cosine-covariance}, \eqref{eq:spatial-kappa22}, and~\eqref{eq:embedded-gaussian-transform}.
Colored symbols give measurements from eight independent seeds of $12{,}000$ fields each, with one standard error as defined in Appendix~\ref{app:embedded-predictions}.
The $q_4=2$ measurements use the three-point amplitude law.}
\label{fig:spatial-cumulants}
\end{figure}

Figure~\ref{fig:spatial-cumulants} compares a fixed amplitude ($c=1$), a three-point law (probabilities $1/2,1/4,1/4$ at $0,\sqrt2,-\sqrt2$), and a Gaussian amplitude ($c\sim\mathcal N(0,1)$).
Their respective fourth moments $q_4$ are $1,2,3$.
At $q_4=2$ the coincident fourth cumulant vanishes, while the separated pairs carry a signal.
At separations where both $R(\boldsymbol\delta)$ and $R(2\boldsymbol\delta)$ are small, Eq.~\eqref{eq:spatial-kappa22} gives $N\kappa_{2,2}\simeq(q_4-1)C_0^2$.
For the parameters of the figure this is approximately $0.0645$ and $0.1290$ at $q_4=2$ and $3$, respectively.

At $q_4=2$, the separated cumulant depends on how the covariance of a single neuron varies with its frequency. On $n_{\rm s}$ sites let $\boldsymbol f_N$ be the vector of field values and $K^{(k)}$ the covariance of a single neuron conditional on $k$. Write $r_i^{(k)}=\cos[k\cdot e(x_i)]$ and $s_i^{(k)}=\sin[k\cdot e(x_i)]$. Then
\begin{equation}
 K^{(k)}_{ij}
 =\E_{c,b}[Y(x_i)Y(x_j)\mid k]
 =C_0\cos[k\cdot(e(x_i)-e(x_j))]\,,
 \quad C_0=\frac{\sigma_c^2}{2}\,,
 \quad C=\E_kK^{(k)}\,.
 \label{eq:feature-conditional-covariance}
\end{equation}
\begin{equation}
 K^{(k)}=C_0\!\left[\boldsymbol r^{(k)}(\boldsymbol r^{(k)})^T+\boldsymbol s^{(k)}(\boldsymbol s^{(k)})^T\right]\,,\qquad \operatorname{rank}K^{(k)}\le2\,.
 \label{eq:app-feature-rank}
\end{equation}
For $T_{ij\ell m}=\cum(f_N(x_i),f_N(x_j),f_N(x_\ell),f_N(x_m))$, the uniform phase integral gives a sum over the three pairings,
\begin{align}
 \E[Y_iY_jY_\ell Y_m\mid k]
 &=\frac{q_4}{2}\sum_{(ij)(\ell m)}K^{(k)}_{ij}K^{(k)}_{\ell m}\,,\nonumber\\
 T_{ij\ell m}
 &=\frac1N\sum_{(ij)(\ell m)}
 \left(\frac{q_4}{2}\Cov_k(K^{(k)}_{ij},K^{(k)}_{\ell m})
 +\left(\frac{q_4}{2}-1\right)C_{ij}C_{\ell m}\right)\,.
 \label{eq:app-general-spatial-tensor}
\end{align}
Here $Y_i=Y(x_i)$.
The terms in this law of total cumulance~\cite{Brillinger:1969conditioning} distinguish the fourth moment at fixed frequency from fluctuations of the conditional covariance.
For a field that is centered and Gaussian conditional on the latent variables, the connected four-point function comes entirely from such covariance fluctuations.
In the cosine ensemble $K^{(k)}_{ii}=C_0$ at every frequency, so at $q_4=2$
\begin{equation}
 \left.\kappa_{2,2}(x,y)\right|_{q_4=2}
 =\frac{\sigma_c^4}{2N}\Var_k[\cos(k\cdot\boldsymbol\delta)]\ge0\,.
 \label{eq:quartic-null-spectral-variance}
\end{equation}
If $\operatorname{rank}C>2$, some entry of $K^{(k)}$ off the diagonal must fluctuate.
Otherwise all its finitely many entries would equal their means almost surely, contradicting the rank bound.
At least one separated pair therefore has $T_{iijj}>0$.
At zero source, a ferromagnetic $\phi^4$ field with the same covariance has $T_{iijj}\le0$ by the Lebowitz inequality.
For $q_4=2$ and $\operatorname{rank}C>2$, this sign discrepancy holds for any embedding and frequency law provided that the amplitude is independent of frequency.

At this value of $q_4$, all projected fourth cumulants obey
\begin{equation}
 \kappa_4(\boldsymbol w^T\boldsymbol f_N)=\frac3N\Var_k(\boldsymbol w^TK^{(k)}\boldsymbol w)\ge0\,,
 \qquad q_4=2\,.
 \label{eq:app-projected-fourth-cumulant}
\end{equation}
The full tensor vanishes precisely when $K^{(k)}=C$ almost surely.
A Rayleigh amplitude with density $2ce^{-c^2}$ for $c\ge0$ gives the same $q_4=2$ as the three-point law.
Here $(c\cos b,c\sin b)$ has independent Gaussian components with variance $1/2$.
The marginal distribution of $f_N$ at each site is therefore exactly Gaussian at every width, even when~\eqref{eq:quartic-null-spectral-variance} is positive.
Conversely, for a deterministic frequency the three-point law gives $T=0$ and $\kappa_6(f_N(x))=-5\sigma_c^6/(8N^2)$.

Whether the residual correlations decay with separation is a separate question at fixed width. Consider translation-invariant plane waves on infinite space with $e(x)=x$ and a spectral transform $R(y)$ that tends to zero as $|y|\to\infty$. Equation~\eqref{eq:spatial-kappa22} then gives $N\kappa_{2,2}(0,y)\to(q_4-1)C_0^2$. The connected correlation of the local squares has the same limit after multiplication by $N$, since it differs by $2NC(0,y)^2$. Fixed amplitude ($q_4=1$) cancels this particular limit. The cumulant of two separated pairs of sites, each with a fixed internal displacement $h$, instead satisfies
\begin{equation}
 \lim_{|y|\to\infty}N\cum\big(f_N(0),f_N(h),f_N(y),f_N(y+h)\big)
 = C_0^2\Var_k[\cos(k\cdot h)],\qquad q_4=1 .
 \label{eq:separated-clusters}
\end{equation}
The fourth moment for a single neuron is $\sigma_c^4[1+R(2h)+R(2y)]/8$ at $q_4=1$, and the sole surviving product of pair covariances is $C_0^2R(h)^2$. A fluctuating frequency shared by the two distant pairs can thus leave a connected correlation of order $1/N$ in this infinite-space limit. Figure~\ref{fig:spatial-cumulants} uses a finite periodic embedding. Clustering in representations with finitely many parameters is discussed in~\cite{Demirtas:2023fir,Ferko:2026luj}.

\subsection{How many field directions can one amplitude law match?}
\label{subsec:eft-locality}

The rank bound also constrains fluctuations in the total power across the $n_{\rm s}$ field directions. For $C\succ0$, the normalized squared radius $Q_N=\boldsymbol f_N^T C^{-1}\boldsymbol f_N$ has mean $n_{\rm s}$. A Gaussian field with covariance $C$ has $\Var(Q_N)=2n_{\rm s}$~\cite{Mardia:1970kurtosis}. To bound the excess at $q_4=2$, define $H^{(k)}=C^{-1/2}K^{(k)}C^{-1/2}$. Then $\E_k H^{(k)}=I$, and rank at most two gives $2\Tr[(H^{(k)})^2]\ge(\Tr H^{(k)})^2$. Contracting the fourth tensor with two inverse covariances yields
\begin{equation}
 \E[Q_N]=n_{\rm s}\,,
 \qquad
 \Var(Q_N)\ge2n_{\rm s}+\frac{n_{\rm s}(n_{\rm s}-2)}{N}\,.
 \label{eq:spatial-radius-variance-bound}
\end{equation}
For $n_{\rm s}\ge3$, keeping the excess below the fraction $\eta$ of the Gaussian variance requires $N\ge(n_{\rm s}-2)/(2\eta)$.
The lower bound is attained by the embedding in Appendix~\ref{app:matching}.
On the full periodic lattice the self-conjugate Fourier modes give a strictly larger variance for direct sampling of a positive spectrum.
At $q_4=1$ the saturating embedding instead gives $\Var(Q_N)=2n_{\rm s}(1-1/N)$ and a negative coincident fourth cumulant.

Changing the fourth amplitude moment can reduce the paired cumulant at the cost of a nonzero coincident cumulant. Fix the width, covariance, embedding, and frequency law, and let $\mathcal P_{\rm amp}$ consist of amplitude laws with unit second moment and finite fourth moment. For a pair with $s_\delta=R(2\boldsymbol\delta)$ and $\mathsf V_\delta=\Var_k[\cos(k\cdot\boldsymbol\delta)]$, the smallest attainable value of the larger absolute cumulant is
\begin{equation}
 \inf_{\nu\in\mathcal P_{\rm amp}}
 \max\{|\kappa_4(f_N(x))|,|\kappa_{2,2}(x,y)|\}
 =\frac{C_0^2}{N}\frac{6\mathsf V_\delta}{5+s_\delta}\,.
 \label{eq:spatial-amplitude-minimax}
\end{equation}
The optimum is attained at $q_4^\star=2-4\mathsf V_\delta/(5+s_\delta)$.
Thus no amplitude law independent of frequency can make a fluctuating pair Gaussian through fourth order.

Matching the full fourth tensor with one amplitude law requires agreement in every linear combination of sites. For $C\succ0$ and any nonzero real smearing $\boldsymbol w$, the directional ratio is one plus the variance of $\boldsymbol w^TK^{(k)}\boldsymbol w$ across frequencies divided by the square of its mean,
\begin{equation}
 \rho(\boldsymbol w)=\frac{\E_k[(\boldsymbol w^TK^{(k)}\boldsymbol w)^2]}{(\boldsymbol w^TC\boldsymbol w)^2}\,,
 \qquad \rho_\star=\max_{\boldsymbol w\ne0}\rho(\boldsymbol w)\,.
 \label{eq:rho-definition}
\end{equation}
A site projection attains $\rho=1$.
The standardized fourth cumulant of $Z_{\boldsymbol w}=\boldsymbol w^T\boldsymbol f_N$ is
\begin{equation}
 \gamma_{4,N}(\boldsymbol w)
 \equiv\frac{\kappa_4(Z_{\boldsymbol w})}{\Var(Z_{\boldsymbol w})^2}
 =\frac3N\left(\frac{q_4\rho(\boldsymbol w)}2-1\right)\,.
 \label{eq:projection-kurtosis-law}
\end{equation}
For the magnetization and an amplitude independent of frequency, this gives
\begin{equation}
 g_R^{\rm cos}=\frac{3z^4}{N}\left(1-\frac{q_4\rho_M}{2}\right)
 \le\frac{3z^4}{N}\left(1-\frac{\rho_M}{2}\right),\qquad
 \rho_M=\rho(V^{-1}\boldsymbol1).
 \label{eq:cosine-coupling-cap}
\end{equation}
For a Gaussian reference, the fourth tensor vanishes. The accuracy of a shared amplitude law is then limited by the direction with the largest absolute standardized cumulant. The optimal uniform error is
\begin{equation}
 \mathcal E_N\equiv\inf_{\nu\in\mathcal P_{\rm amp}}\sup_{\boldsymbol w\ne0}|\gamma_{4,N}(\boldsymbol w)|
 =\frac3N
 \begin{cases}
 (\rho_\star-1)/(\rho_\star+1)\,,&1\le\rho_\star\le3\,,\\
 \rho_\star/2-1\,,&\rho_\star\ge3\,.
 \end{cases}
 \label{eq:uniform-amplitude-minimax}
\end{equation}
The maximum $\rho_\star$ is at least the mean of $\rho(\boldsymbol w)$ over smearings with $C^{1/2}\boldsymbol w$ uniform on the unit sphere. The rank bound gives a lower bound on this mean, and the optimal error increases with $\rho_\star$. For $n_{\rm s}\ge3$ this yields
\begin{equation}
 \rho_\star\ge\frac{2n_{\rm s}}{n_{\rm s}+2}\,,
 \qquad
 \mathcal E_N\ge\frac{3(n_{\rm s}-2)}{N(3n_{\rm s}+2)}\,.
 \label{eq:uniform-fourth-error-floor}
\end{equation}
An interacting target specifies a directional cumulant $\gamma_{\rm target}(\boldsymbol w)=\kappa_4(\boldsymbol w^T\boldsymbol\phi)/(\boldsymbol w^TC\boldsymbol w)^2$. Matching its full fourth tensor requires the same admissible amplitude moment in every direction. By Eq.~\eqref{eq:projection-kurtosis-law}, this means
\begin{equation}
 q_{\rm req}(\boldsymbol w)
 =\frac2{\rho(\boldsymbol w)}\left[1+\frac N3\gamma_{\rm target}(\boldsymbol w)\right]
 \equiv q\ge1
 \qquad\hbox{for every }\boldsymbol w\ne0\,.
 \label{eq:app-target-fourth-feasibility}
\end{equation}
The common value $q$ is realizable by a three-point law, and equality of quartic forms determines the symmetric tensor by polarization.
In particular, matching a single site and the magnetization imposes
\begin{equation}
 2\left[1+\frac N3\gamma_{\rm site}(x)\right]
 =\frac2{\rho_M}\left(1-\frac{Ng_R}{3z^4}\right)\ge1\,.
 \label{eq:target-site-magnetization-matching}
\end{equation}
Here $\gamma_{\rm site}(x)=\kappa_4(\phi_x)/C(x,x)^2$.
These are tests of fourth moments.
Higher connected correlators supply independent constraints on equality of field laws.
Appendix~\ref{app:matching} gives the optimization and the connection with random Fourier feature variance.

\section{The four-dimensional target coupling}
\label{subsec:4d-phi4}

We simulate the periodic scalar action~\eqref{eq:lattice-phi4-action} in field coordinates at $\lambda=0.4$ ($g_0=9.6$). The production ensembles test the Binder and first-shell inequality directly at their simulated masses. Matching the volumes at $z=L\mdisp=3$ then puts the width ceilings for the magnetization coupling on a common scale.

\subsection{Measuring and matching the target}
\label{sec:production-measurement}
We use $V=L^4$ and the Fourier convention~\eqref{eq:fourier-convention}. For each configuration we measure $q_{\min}=\tfrac14\sum_{\alpha=1}^4|\widetilde\phi_{(2\pi/L)\hat e_\alpha}|^2$. Its expectation is the mean power on the lowest shell, since opposite momenta have the same power.
Equation~\eqref{eq:4d-mass-scheme} defines the mass $\mu$ from the second moment.
For a free lattice scalar of mass parameter $\mu$, the conversion to $\mdisp$ gives the energy at zero momentum.
We use the same conversion in the interacting theory.
References~\cite{Wolff:2009ke,Weisz:2010xx} use $\mu$ directly to define their couplings in finite volume at fixed $z$.
With $\chi_2=V\kappa_2(M)$, $\chi_4=V^3\kappa_4(M)$, and $g_{\rm SM}=-\mu^4\chi_4/\chi_2^2$, the same ensemble gives
\begin{equation}
 \frac{g_R}{g_{\rm SM}}=
 \left[\frac{z/L}{2\sinh(z/2L)}\right]^4
 =1-\frac{z^2}{6L^2}+O(L^{-4})\,.
 \label{eq:4d-mass-scheme-conversion}
\end{equation}
Values converted on the $L\mdisp=3$ trajectory appear in Table~\ref{tab:4d-summary}.
Fixing $L\mu=3$ would select different bare masses.
The benchmark also uses a finite bare coupling.
In the hopping convention with site potential $s^2+\lambda_{\rm LW}(s^2-1)^2$ and hopping $-2\kappa\sum_{x,\alpha}s_xs_{x+\hat\alpha}$, the rescaling $\phi=\sqrt{2\kappa}\,s$ gives $\lambda_{\rm LW}=4\kappa^2\lambda$ and $1-2\lambda_{\rm LW}=\kappa(8+m_0^2)$.
Our endpoints have $\kappa=0.1284$--$0.1294$ and $\lambda_{\rm LW}=0.0264$--$0.0268$, well away from the Ising limit studied in Ref.~\cite{Wolff:2009ke}.

Each sweep set combines local Metropolis proposals, two Metropolis-corrected reflection sweeps, and a uniform-mode update. At each volume we simulate two masses bracketing $z=3$ (Table~\ref{tab:rg1-endpoints}). Each mass and volume uses independent chains, for a total of 200 primary chains and $123{,}988{,}000$ measurements.
Conditioning on the nonuniform field gives a way to reduce noise in the moments of $M$. Write $\phi_x=u+\psi_x$, with $u=M$ and $\sum_x\psi_x=0$. At fixed $\psi$ we evaluate $r_n(\psi)=\E[u^n\mid\psi]$ for $n=2,4$ using the one-dimensional density in Eq.~\eqref{eq:4d-conditional-uniform-mode}. We then average over the sampled backgrounds and form the connected subtraction,
\begin{equation}
 \kappa_4(M)=\langle r_4\rangle-3\langle r_2\rangle^2\,.
 \label{eq:4d-rb-cumulant}
\end{equation}
The order matters because $r_2$ varies across backgrounds. Squaring its average gives the connected subtraction for the full ensemble. The conditional estimate of $G(0)$ is $V\langle r_2\rangle$, and $q_{\min}$ is unchanged by the uniform-mode average. Appendix~\ref{app:4d-phi4} gives the algorithm, quadrature checks, and error analysis.

\begin{table}[t]
\centering\small
\begin{tabular}{rrrrrr}
\toprule
$L$ & $m_0^2$ & $z$ & $g_R$ & Chains & Measurements/chain\\
\midrule
12 & $-0.6250$ & $2.96929(33)$ & $5.7638(129)$ & 8 & $2{,}525{,}000$\\
12 & $-0.6223$ & $3.02331(39)$ & $5.7944(160)$ & 8 & $2{,}525{,}000$\\
16 & $-0.6570$ & $2.93461(56)$ & $5.6028(260)$ & 8 & $2{,}486{,}000$\\
16 & $-0.6535$ & $3.05854(53)$ & $5.6787(241)$ & 8 & $2{,}486{,}000$\\
24 & $-0.6782$ & $2.98638(131)$ & $5.4382(790)$ & 26 & $296{,}000$\\
24 & $-0.6768$ & $3.09648(122)$ & $5.2119(909)$ & 26 & $296{,}000$\\
32 & $-0.6864$ & $2.96136(124)$ & $5.2378(951)$ & 58 & $245{,}000$\\
32 & $-0.6856$ & $3.07289(126)$ & $5.3207(1055)$ & 58 & $245{,}000$\\
\bottomrule
\end{tabular}
\caption{Production endpoints at $\lambda=0.4$.
Parentheses give one standard error from the conditional estimator at fixed bare mass, using eight contiguous blocks per chain.
Each chain discarded $5{,}000$ thermalization sweep sets.}
\label{tab:rg1-endpoints}
\end{table}

The joint constraint~\eqref{eq:mixed-power-obstruction} can be tested directly at the eight simulated masses. On the two $L=12$ ensembles, the raw estimates of $(\mathcal C_{0,\min},U_4)$ are $(-0.01454(16),0.02468(31))$ at $m_0^2=-0.6250$ and $(-0.01402(15),0.02354(31))$ at $m_0^2=-0.6223$. The covariance alone would require widths of about $69$ and $71$, respectively, while the Binder cumulant caps them at about $20$ and $21$. The paired sums $\mathcal C_{0,\min}+2U_4$ are $0.03482(68)$ and $0.03305(68)$, respectively. The paired sum is positive at all eight simulated endpoints. Using eight contiguous blocks per chain, the smallest ratio of the estimated sum to its jackknife standard error is $18.94$ at $L=24$ and $m_0^2=-0.6768$ (Appendix~\ref{app:benchmark-updates}).

Matching at $z=3$ compares the couplings at the same mass in box units. For each estimator we determine $(z_-,g_-)$ and $(z_+,g_+)$ from its own endpoint moments, then interpolate
\begin{equation}
 t_{\rm int}=\frac{3-z_-}{z_+-z_-}\,,\qquad
 g_{\rm lin}(3)=(1-t_{\rm int})g_-+t_{\rm int}g_+\,.
 \label{eq:4d-mass-interpolation}
\end{equation}
Our primary errors are one standard error from a joint jackknife with eight contiguous blocks per chain.
We repeat the mass determination and interpolation after each block deletion, retaining the correlations among the primitive moments and between $z$ and $g_R$.
As checks, we delete whole chains and compute a secondary error envelope from the endpoint marginal errors as in~\eqref{eq:4d-interpolation-envelope}.
For a twice differentiable mass response the interpolation bias at the population endpoints is
\begin{equation}
 g_{\rm lin}(3)-g_R(3)=c_L g_R''(z_\dagger)\,,\qquad
 c_L=\tfrac12(3-z_-)(z_+-3)\,,\qquad z_-<z_\dagger<z_+\,.
 \label{eq:4d-interpolation-remainder}
\end{equation}
The measured brackets determine $c_L$ in Table~\ref{tab:4d-summary}.

\begin{table}[t]
\centering\small
\setlength{\tabcolsep}{5pt}
\begin{tabular}{rccccc}
\toprule
$L$ & $g_R(L,3)$ & $g_{\rm SM}$ & General i.i.d. & Cosine & $10^3c_L$\\
\midrule
12 & $5.7812(106)$ & $5.8417(107)$ & $28.02(5)$ & $21.02(4)$ & $0.358$\\
16 & $5.6428(177)$ & $5.6760(178)$ & $28.71(9)$ & $21.53(7)$ & $1.914$\\
24 & $5.4102(701)$ & $5.4243(703)$ & $29.94(39)$ & $22.46(29)$ & $0.657$\\
32 & $5.2665(721)$ & $5.2743(722)$ & $30.76(42)$ & $23.07(32)$ & $1.408$\\
\bottomrule
\end{tabular}
\caption{Conditional estimates at $L\mdisp=3$.
The conversion on this trajectory gives the coupling $g_{\rm SM}$ defined using the second moment mass.
The width columns give the real-valued magnetization ceilings $2z^4/g_R$ and $3z^4/(2g_R)$ with statistical errors propagated to first order.
Parentheses give one standard error from the joint jackknife with eight blocks per chain.
The last column gives the measured coefficient of the curvature in Eq.~\eqref{eq:4d-interpolation-remainder}.}
\label{tab:4d-summary}
\end{table}

Changing the mass interpolant from $g_R$ to $U_4$ shifts the matched values by $+0.00408(36)$, $+0.02099(148)$, $+0.01086(214)$ and $+0.01342(472)$ in increasing volume order. At $L=16$, the shift of $0.0210$ slightly exceeds the primary statistical error of $0.0177$ in Table~\ref{tab:4d-summary}.
The explicit mass factor in $g_R=3z^4U_4$ accounts for the leading shift. The $L=12$ to $32$ decrease is $0.5053(741)$ with Binder interpolation and $0.5112(715)$ when fitting a common mass-response slope across volumes (Appendix~\ref{app:benchmark-updates}).

The shared histories also let us compare estimator precision at fixed sampling effort. With eight blocks per chain, the jackknife estimates the ratio of raw to conditional variance as $26.2$, $10.9$, $3.37$, and $2.10$ in increasing volume order. As a comparator without conditional quadrature, we fit 24 Schwinger--Dyson controls on one group of chains and evaluate them on the other, then exchange the groups. Its variance estimates are within $2\%$ of those of the conditional estimator. Figure~\ref{fig:4d-estimators} and Appendix~\ref{app:4d-phi4} give the paired differences, reblocking results, and timings.

\subsection{Cutoff dependence}
\label{sec:cutoff-dependence}
\begin{figure}[t]
\centering
\paperfigure[width=.62\linewidth]{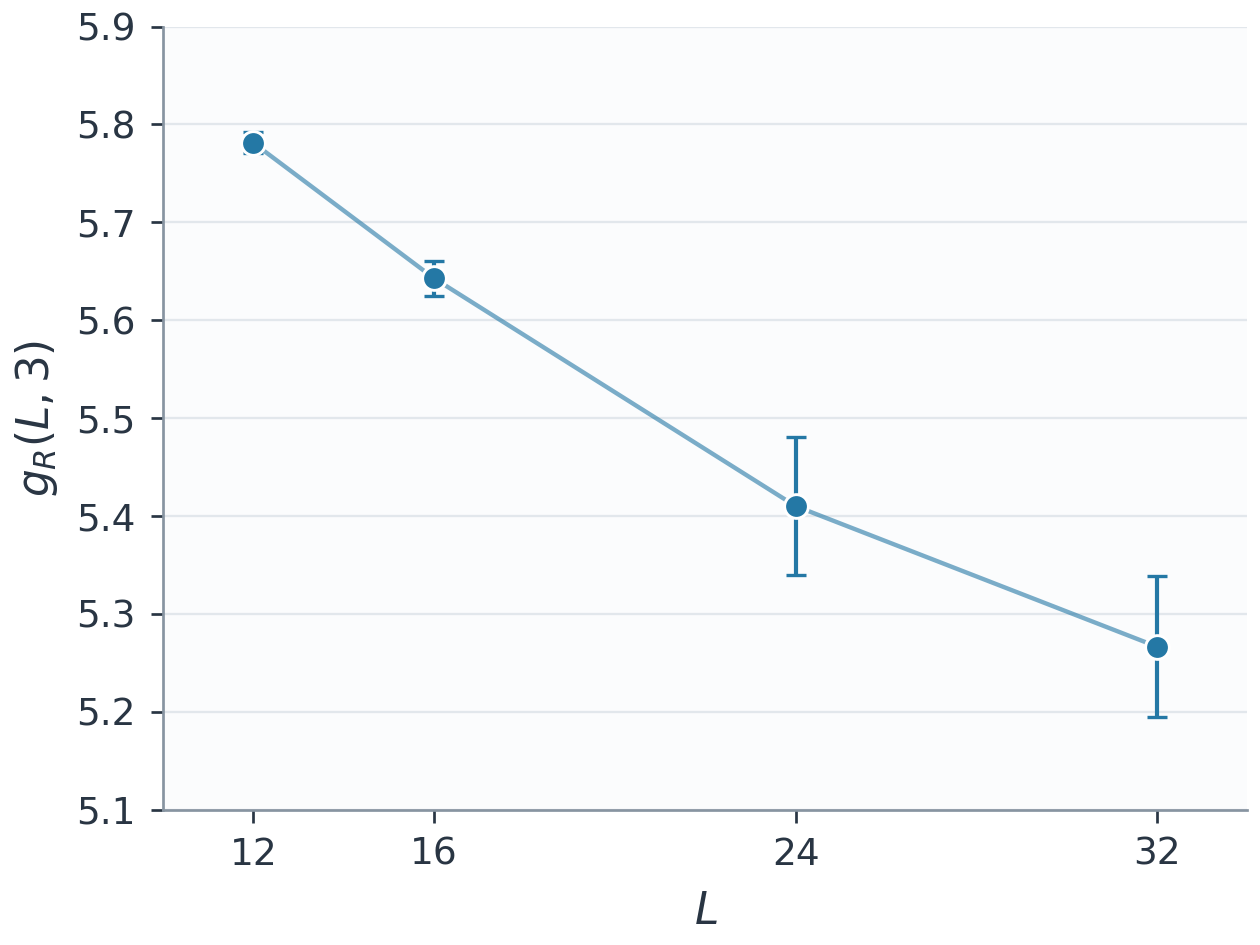}
\caption{The conditional magnetization coupling at fixed $\lambda=0.4$ and $z=3$, versus the number of sites per direction.
The bars show the primary joint jackknife error in Table~\ref{tab:4d-summary}.
The connecting line guides the eye.}
\label{fig:4d-running}
\end{figure}

Figure~\ref{fig:4d-running} shows the four measured couplings.
The endpoint decrease is $0.5147\pm0.0728$ with eight blocks per chain and $0.5147\pm0.0754$ when we delete whole chains.
The final step alone is $g_R(24,3)-g_R(32,3)=0.1436\pm0.1005$.
All three errors are statistical under Eq.~\eqref{eq:4d-mass-interpolation}.

To assess how well the four volumes distinguish running from cutoff effects, we compare candidate functions for the inverse coupling, minimizing squared residuals in $g_R$ with independent primary errors.
Table~\ref{tab:running-model-comparison} gives the fit parameters and their standard errors.
We divide each residual by its standard error and form the Jacobian $J$ of these normalized residuals.
The inverse normal matrix $(J^TJ)^{-1}$ gives the covariance of the fit parameters.
A constant coupling gives $\chi^2=109.8$ with three residual degrees of freedom.
At one loop the logarithm has fixed slope $b_1=3/(16\pi^2)$.
Fitting only the intercept gives $4.10$ with the same degrees of freedom.
At two loops in the continuum, $h=1/g_R$ obeys $\dd h/\dd\log L=b_1+b_2/h$, with $b_2=-17/[3(16\pi^2)^2]$~\cite{Luscher:1987ay,Weisz:2010xx}.
At $g_R=5.5$ the local slope is about $0.01775$, a $6.6\%$ shift from $b_1$.
Both comparisons omit cutoff terms.

\begin{table}[t]
\centering\small
\setlength{\tabcolsep}{4.5pt}
\begin{tabular}{lrrrrrr}
\toprule
Model & $A$ & $B$ & $D$ & $E$ & $\chi^2$ & $n_{\rm dof}$\\
\midrule
Constant         & $0.17447(27)$ & --- & --- & --- & 109.80 & 3\\
One loop         & $0.17265(27)$ & $b_1$ & --- & --- & 4.097 & 3\\
Two loops        & $0.17276(27)$ & --- & --- & --- & 1.779 & 3\\
Logarithm        & $0.17291(31)$ & $0.01604(160)$ & --- & --- & 0.691 & 2\\
One loop + $L^{-2}$ & $0.1704(11)$ & $b_1$ & $0.37(18)$ & --- & 0.131 & 2\\
Logarithm + $L^{-2}$ & $0.1689(50)$ & $0.02103(638)$ & $0.59(73)$ & --- & 0.0293 & 1\\
$L^{-2}$ only    & $0.1850(11)$ & --- & $-1.75(18)$ & --- & 11.43 & 2\\
$L^{-2}+L^{-4}$  & $0.1952(34)$ & --- & $-6.4(14)$ & $465(141)$ & 0.105 & 1\\
\bottomrule
\end{tabular}
\caption{Fits to the four matched couplings.
For the flow at two loops we integrate from $h(12)=A$.
The other models take the form $1/g_R=A+B\log(L/12)+D/L^2+E/L^4$, with absent terms indicated by a dash.
$b_1$ is fixed.
Errors use the primary standard errors in Table~\ref{tab:4d-summary} without residual rescaling.}
\label{tab:running-model-comparison}
\end{table}

The logarithm with an $L^{-2}$ correction and the polynomial in $L^{-2}$ both describe the measured interval. Converting to $g_{\rm SM}$ on the same ensembles brings the couplings closer to the one- and two-loop curves. Appendix~\ref{app:statistical-details} gives the fits and their sensitivity to the mass convention.

\section{Triviality and parameter correlations}
\label{sec:triviality}

The finite-volume decrease sets the scale of the interaction over the volumes measured. Along a trajectory to a Gaussian continuum field, the width bounds also depend on how quickly that interaction vanishes. In a Gaussian field, the smeared correlations obey Wick's rule, so every even moment is a sum over products of two-point functions. Aizenman and Duminil-Copin proved Gaussianity of the scaling limits in infinite volume for ferromagnetic Ising and $\phi^4$ models with interactions between nearest neighbors at and near criticality~\cite{Aizenman:2019yuo,Aizenman:2024corr}. On a four-dimensional torus, Bauerschmidt, Brydges, and Slade obtained a multiple of the massive Gaussian free field in the scaling limit for sufficiently small bare quartic coupling and a suitable tuning of the mass~\cite{Bauerschmidt:2014torus}. At fixed $z$, the magnetization coupling tracks the departure from Wick's rule through the standardized fourth cumulant of the field averaged over the box.

\subsection{Logarithmic running and the width bound}

Reintroduce the physical lattice spacing $a$ and box side $\ell$, so $L=\ell/a$ and $\mdisp^{\rm phys}=\mdisp/a$.
Keep the physical box and the bare quartic coefficient fixed, and tune the bare mass so that $z=L\mdisp=\ell\mdisp^{\rm phys}$ stays fixed as $a\to0$.
For $g_0=24\lambda$, the continuum expansion at weak coupling gives, after dropping cutoff terms,~\cite{Luscher:1987ay,Weisz:2010xx}
\begin{equation}
 \left.\frac{\dd g_R}{\dd\log L}\right|_{\lambda,z}
 =-b_1g_R^2-b_2g_R^3+O(g_R^4)\,,
 \qquad b_1=\frac3{16\pi^2}\,,\qquad b_2=-\frac{17}{3(16\pi^2)^2}\,.
 \label{eq:triviality-beta}
\end{equation}
In this scheme the continuum coefficients at one and two loops are independent of the value chosen for $z$.
Under perturbative scaling, integration gives
\begin{equation}
 \frac1{g_R(L,z)}=b_1\log L+\frac{b_2}{b_1}\log\log L+O(1)\,.
 \label{eq:triviality-log-limit}
\end{equation}
The leading term gives $g_R\sim 1/(b_1\log L)$, and the finite term depends on the trajectory.
Lattice studies at fixed $z$ have tested this running on periodic boxes and examined how the constant field mode affects perturbation theory at small $z$~\cite{Wolff:2009ke,Weisz:2010xx}.
With antiperiodic boundary conditions the zero mode is absent, and Hogervorst and Wolff found closer agreement with perturbation theory~\cite{Hogervorst:2011torus}.
A scheme adapted to the broken phase also gives a running coupling that follows the perturbative prediction~\cite{Siefert:2014broken}.
On our periodic boxes at $z=3$, the flow at two loops describes the four couplings with $\chi^2=1.78$ for three degrees of freedom (Table~\ref{tab:running-model-comparison}).

The width ceiling along the trajectory follows from the weak-coupling asymptotic form~\eqref{eq:triviality-log-limit}. If a centered i.i.d.\ sum of $N(L)$ neurons reproduces the positive magnetization coupling at each cutoff, then
\begin{equation}
 N(L)\le
 \begin{cases}
 2b_1z^4\log L+O(\log\log L)\,,&\text{general i.i.d.\ neurons}\,,\\
 \frac32b_1z^4\log L+O(\log\log L)\,,&\text{cosines with uniform phase}\,.
 \end{cases}
 \label{eq:triviality-width-cutoff}
\end{equation}
At $z=3$ the leading coefficients are $3.08$ and $2.31$. For example, the leading term of the general bound at $L=12$ is $7.6$, compared with the ceiling $28.0$ obtained from the measured coupling.
If a relative error $\epsilon<1$ in $g_R$ is allowed, each ceiling increases by $1/(1-\epsilon)$.
If $N$ is proportional to the number of sites $L^4$ and the neural coupling stays nonnegative, that coupling is $O(L^{-4})$.
Its absolute difference from the target tends to zero, while its relative error tends to one.
Even ensembles that reach the same Gaussian limit can therefore differ by the full size of the leading interaction at finite cutoff.
The factor $z^4$ in the ceiling also specifies the role of the trajectory.
At fixed lattice mass and increasing physical volume, $z$ grows with $L$.

Matching the full lattice law also requires the correct fourth cumulant at a site. For the massive free propagator $C_{\rm free}(x-y)$, the tree-level expression identifies the contraction that enters the local width bound,
\begin{equation}
 \frac{\kappa_4(\phi_x)}{\kappa_2(\phi_x)^2}
 =-24\lambda\,\frac{\sum_y C_{\rm free}(x-y)^4}{C_{\rm free}(0)^2}
 +O(\lambda^2)\,.
 \label{eq:site-tree-bound}
\end{equation}
Here $C_{\rm free}(0)$ is the position-space covariance at coincident sites. At the free mass corresponding to $z=3$, the leading term at $\lambda=0.4$ is $-0.225$ for $L=12$ and $-0.232$ for $L=32$. The exact site cumulant, when negative, supplies a local width bound through~\eqref{eq:triviality-iid-kurtosis}. It probes a different contraction of the four-point function from $g_R$, so the logarithmic ceiling for magnetization gives no prediction for the site bound.

\subsection{Gaussian magnetization and the continuum field}
\label{subsec:gaussian-magnetization}

The width bounds constrain a connected moment at each cutoff. For magnetization, the sign of the coupling also controls the large-width limit of the standardized observable, even when the neuron law changes with $N$. Let $m_j$ be the magnetization contribution from neuron $j=1,\ldots,N$. At each width the contributions are independent, identically distributed, and centered, with nonzero variance and finite fourth moment. For $M_N=N^{-1/2}\sum_{j=1}^N m_j$,
\begin{equation}
 \kappa_2(M_N)=\E[m_1^2]\,,
 \qquad
 \kappa_4(M_N)=\frac{\E[m_1^4]-3\E[m_1^2]^2}{N}\,.
 \label{eq:app-triviality-iid-moments}
\end{equation}
At every width, a nonnegative coupling therefore implies $\E[m_1^4]/\E[m_1^2]^2\le3$.
Here the variance is nonzero and all moments refer to the law at that width.
Normalize the individual contributions by $W_{N,j}=m_j/\sqrt{N\E[m_1^2]}$.
Their total variance is one, while their fourth moments satisfy
\begin{equation}
 \sum_{j=1}^N\Var(W_{N,j})=1\,,
 \qquad
 \sum_{j=1}^N\E[W_{N,j}^4]
 =\frac{\E[m_1^4]}{N\E[m_1^2]^2}
 \le\frac3N\longrightarrow0\,.
 \label{eq:app-triviality-lyapunov}
\end{equation}
The bound establishes the Lyapunov condition for Gaussian convergence of the standardized magnetization $M_N/\sqrt{\Var(M_N)}$.
To obtain a Gaussian continuum field by this argument, one must establish Gaussian convergence for linear combinations of smeared fields, convergence of their covariances, and tightness of the field distributions.

\subsection{The contribution of parameter correlations}

The exact readout $\phi=A\theta$ retains the connected moments through the joint law of $\theta$. For real field weights $\boldsymbol w\in\mathbb R^V$, define $X_{\boldsymbol w}=\sum_xw_x\phi_x$. The corresponding parameter weights are $\boldsymbol w_\theta=A^T\boldsymbol w$, where $w_{\theta,i}$ multiplies $\theta_i$ for $i=1,\ldots,V$. The fourth cumulant is
\begin{equation}
 \kappa_4(X_{\boldsymbol w})=\sum_{i,j,k,l}w_{\theta,i}w_{\theta,j}w_{\theta,k}w_{\theta,l}
 \cum(\theta_i,\theta_j,\theta_k,\theta_l)\,.
 \label{eq:triviality-correlated-cumulant}
\end{equation}
This contraction relates observable cumulants to parameter correlations~\cite{Halverson:2021aot,Demirtas:2023fir}.
For independent centered parameters of unit variance and finite fourth moment, with $\Var(X_{\boldsymbol w})>0$, the scalar bound $\kappa_4(\theta_i)\ge-2$ gives
\begin{equation}
 \frac{\kappa_4(X_{\boldsymbol w})}{\Var(X_{\boldsymbol w})^2}
 \ge-\frac{2}{N_{\rm eff}}\,,
 \qquad
 N_{\rm eff}=
 \frac{\left(\sum_i w_{\theta,i}^2\right)^2}{\sum_i w_{\theta,i}^4}\,.
 \label{eq:independent-effective-width}
\end{equation}
The effective width therefore depends on the observable weights.
For a square readout invariant under translations, $A_{xi}=h_A(x-i)$ in site coordinates, where $h_A$ is the convolution kernel.
The magnetization weights are then equal, giving $N_{\rm eff}=V$ and $g_R\le2z^4/V$.
At $z=3$ and $V=12^4$, this ceiling is $7.8\times10^{-3}$, approximately $740$ times smaller than the measured coupling near $5.78$.
A product law imposed in a real Fourier basis instead has $N_{\rm eff}=1$ for magnetization, which couples only to its zero mode.
Independence is a condition on the chosen coordinates, and rotation generally correlates non-Gaussian product laws.

In whitened site coordinates we can quantify how much of the coupling the mixed cumulants must supply. Let $C$ be the positive definite translation invariant target covariance and $I$ the $V\times V$ identity. Take $\theta=C^{-1/2}\phi$, so that $\Cov(\theta)=I$. Let $\boldsymbol1\in\mathbb R^V$ have every entry equal to one. Since $C^{1/2}\boldsymbol 1=\sqrt{G(0)}\,\boldsymbol 1$, the magnetization coupling satisfies
\begin{equation}
 g_R=-\frac{z^4}{V^2}
 \sum_{i,j,k,l}\cum(\theta_i,\theta_j,\theta_k,\theta_l)\,.
 \label{eq:whitened-parameter-coupling}
\end{equation}
Separate the terms with all four indices equal from the remaining sum, denoted $\sum_{\rm mixed}$.
The bound $\kappa_4(\theta_i)\ge-2$ then implies
\begin{equation}
 \sum_{\rm mixed}\cum(\theta_i,\theta_j,\theta_k,\theta_l)
 \le-\frac{g_RV^2}{z^4}+2V\,.
 \label{eq:mixed-parameter-cumulant-requirement}
\end{equation}
A positive coupling bounded away from zero requires an aggregate negative mixed fourth cumulant of at least order $V^2$ in these site coordinates.
Along~\eqref{eq:triviality-log-limit}, the required magnitude is at least of order $V^2/\log L$.
The full sum in~\eqref{eq:whitened-parameter-coupling} has $V^4$ terms and average $-g_R/(z^4V^2)$, so individual cumulants need not grow with volume to produce the required aggregate.

An orthogonal rotation with $\theta^{\rm rot}_1=V^{-1/2}\sum_i\theta_i=M/\sqrt{\Var(M)}$ preserves identity covariance but gives $g_R=-z^4\kappa_4(\theta^{\rm rot}_1)$ through a single diagonal cumulant.
The contracted tensor in~\eqref{eq:triviality-correlated-cumulant} is invariant.
The division into diagonal and mixed terms depends on the coordinates.

The local quartic vertex gives a direct check of how these parameter correlations recover the magnetization coupling. Let $\Delta$ be the Laplacian coupling nearest neighbors on the periodic lattice, with eigenvalues $-\widehat p^2$. At fixed finite lattice, choose the Gaussian covariance $C_{\rm free}=(-\Delta+m_{\rm G}^2)^{-1}$ with $m_{\rm G}>0$, allowing a quadratic counterterm of order $\lambda$. Set $A_0=C_{\rm free}^{1/2}$ and let $C_\lambda=C_{\rm free}+O(\lambda)$ be the interacting covariance. Whitening the field by $\theta=C_\lambda^{-1/2}\phi$ gives the connected fourth cumulant
\begin{equation}
 \cum(\theta_i,\theta_j,\theta_k,\theta_l)
 =-g_0\sum_x(A_0)_{xi}(A_0)_{xj}(A_0)_{xk}(A_0)_{xl}
 +O(\lambda^2)\,,
 \qquad g_0=24\lambda\,.
 \label{eq:whitened-local-vertex}
\end{equation}
The order $\lambda$ change of whitening affects this fourth cumulant only at order $\lambda^2$.
Using $\sum_i(A_0)_{xi}=m_{\rm G}^{-1}$ and $\mu=m_{\rm G}+O(\lambda)$ in the magnetization contraction, together with $V=L^4$ and $z=L\mdisp$, gives
\begin{equation}
 g_{\rm SM}=g_0+O(\lambda^2)\,,
 \qquad
 g_R=g_0\left(\frac{\mdisp}{\mu}\right)^4+O(\lambda^2)\,.
 \label{eq:whitened-vertex-coupling}
\end{equation}
The factor in~\eqref{eq:4d-mass-scheme-conversion} is thus recovered with the coupling normalization used here.
The mixed parameter cumulants express the local interaction through the chosen readout, and their perturbative expansion at fixed lattice checks this normalization.

\section{Discussion}
\label{sec:discussion}

Connected observables quantify what a neural representation must retain from the interacting lattice measure.
The exact linear readout provides a reference against which the bounds at finite width and on spatial fourth cumulants constrain independent neuron ensembles.
The mixed derivative in~\eqref{eq:quartic-product-test} further shows that every fixed invertible square linear readout of this coupled quartic target has a statistically dependent amplitude law.
The distribution of those correlations among diagonal and mixed parameter cumulants depends on the basis, while the scalar contraction determining a fixed field observable's fourth cumulant is unchanged.

At $z=3$, the direct Fourier draw assigns too little weight to the zero mode to produce a positive coupling. For a general additive i.i.d.\ ensemble, magnetization bounds the width even when the common neuron law changes with the cutoff. The four-dimensional data put the magnetization ceiling on the scale of tens of neurons. Along the perturbative trajectory at fixed $z$, this ceiling grows logarithmically. At widths proportional to the lattice volume, a nonnegative coupling from such an ensemble decays faster than the target coupling. In the exact readout the joint amplitude law retains the interaction with one amplitude per site.

The mixed fourth moment in~\eqref{eq:uniform-background-obstruction} tests the full Gibbs fourth tensor at every positive bare quartic coupling. In the simulations the Binder cumulant and the zero-mode and first-shell power covariance suffice to expose the mismatch. A frequency allocation that fits the Binder cumulant must overstate the anticorrelation of those powers in the independent cosine family.

A lattice gauge extension would require group-valued, gauge-equivariant link readouts and a parameter measure inducing the Wilson weight with respect to the product Haar measure~\cite{Wilson:1974sk,Abbott:2022qcd}. The continuum NNFT realization of free Maxwell theory provides a related gauge-field construction~\cite{Ferko:2026gauge}.

\subsection*{Data availability}
The production version is identified by commit
\href{https://github.com/BrandonJRobinson/Neural-Lattice-Fields/commit/59081ad9ee6653923e16fc7eb9436c9a3f7235a9}{\texttt{59081ad9ee66}}
of \emph{Neural Lattice Fields}, version~0.1.0~\cite{Robinson:2026nnlf}.
The \href{https://github.com/BrandonJRobinson/Neural-Lattice-Fields/tree/dc67c700cd00ccf68179f0aff4a02b0f5029e439/replay/manuscript}{manuscript replay} includes \nolinkurl{running_summaries.csv}, which records the primary joint jackknife errors and the secondary error envelope. The driver \nolinkurl{reanalyse_benchmark.py} reproduces the benchmark fits, mass-interpolation checks, free-field control, raw and conditional estimator variance comparison, and reference-kernel diagnostics from the saved chain summaries. The script \nolinkurl{replay_mixed_power.py} uses the archived RG-1 measurements to reproduce the joint Binder and power test at all eight simulated endpoints in Appendix~\ref{app:benchmark-updates}. The replay documentation provides the commands, input identifiers, and checksums.
The project code uses the MIT license, and the project data use CC~BY~4.0.

\acknowledgments
The authors thank Christian Ferko for helpful comments on the draft.  The authors are grateful to the Banff International Research Station and the workshop ``DANGER: Data, Numbers, and Geometry'' in April 2026, at which time this project was initiated.
V.J.~thanks the NSF Institute for Artificial Intelligence and Fundamental Interactions (IAIFI) and the Department of Physics at Northeastern University for hospitality during his sabbatical.
V.J.~is supported by the South African Research Chairs Initiative of the Department of Science, Technology, and Innovation and the National Research Foundation (grant 78554).
B.R.~is supported by NWO Vidi grant 016.Vidi.189.182.

Computations were performed using the University of Amsterdam - Science Faculty (UvA/FNWI) High Performance Computing Facility, a centrally managed computational resource available to UvA/FNWI researchers including faculty, staff, students, and collaborators.

\appendix
\section{Fourth moments of the cosine ensemble}
\label{app:matching}
\label{app:radius-proof}

\subsection{Matrix bounds}
The excess variance of the squared field norm collects the connected fourth moments that survive cancellation at one site. For the independent cosine neurons of Section~\ref{sec:finitewidth}, take $q_4=2$ and let $\lambda_1\ge\cdots\ge\lambda_{n_{\rm s}}\ge0$ be the eigenvalues of $C$, with $n_{\rm s}\ge3$. The fixed diagonal of $K^{(k)}$ gives $\Tr K^{(k)}=\Tr C$. Contracting~\eqref{eq:app-general-spatial-tensor} gives
\begin{align}
 \Var(\|\boldsymbol f_N\|^2)-2\Tr(C^2)
 &=\frac2N\E_k\|K^{(k)}-C\|_F^2\ge\frac1N\left\{
 2\sum_{j>2}\lambda_j^2+\left(\sum_{j>2}\lambda_j\right)^2
 \right\}\,.
 \label{eq:app-spatial-spectrum-bound}
\end{align}
To bound the squared Frobenius norm $\|K^{(k)}-C\|_F^2$, let $\alpha_1\ge\alpha_2\ge0$ be the possibly nonzero eigenvalues of $K^{(k)}$. Here $\|A\|_F^2=\Tr(A^TA)$.

The Hoffman--Wielandt inequality~\cite{Hoffman:1953spectrum} bounds the squared Frobenius distance below by
\begin{equation}
 \sum_{j>2}\lambda_j^2+(\alpha_1-\lambda_1)^2+(\alpha_2-\lambda_2)^2\,.
 \label{eq:app-eigenvalue-alignment}
\end{equation}
The trace constraint sets the sum of the last two differences to $\sum_{j>2}\lambda_j$, so the sum of their squares is at least $(\sum_{j>2}\lambda_j)^2/2$.
This trace contribution supplements the usual rank approximation bound~\cite{Eckart:1936rank}.

To attain~\eqref{eq:app-radius-bound-proof}, take $e(x_i)$ to be the $i$th standard basis vector of $\R^{n_{\rm s}}$, set $\sigma_c=\sqrt2$, and let $\nu_i$ be independent fair Bernoulli variables.
Choose
\begin{equation}
 k_i=\frac{\pi(i-1)}{n_{\rm s}}+\pi\nu_i\,,
 \qquad \mathbb P(\nu_i=0)=\mathbb P(\nu_i=1)=\frac12\,.
 \label{eq:app-radius-saturating-embedding}
\end{equation}
For an independent uniform phase and amplitude of unit second moment, averaging the independent signs gives $C=I$.
Each $H^{(k)}=K^{(k)}$ is conjugate by a diagonal sign matrix to $\cos[\pi(i-j)/n_{\rm s}]$, with two nonzero eigenvalues $n_{\rm s}/2$.
Hence $\Tr H^{(k)}=n_{\rm s}$ and $\Tr[(H^{(k)})^2]=n_{\rm s}^2/2$ at every frequency.
Equality in~\eqref{eq:app-radius-bound-proof} gives $\Var(Q_N)=2n_{\rm s}+[(q_4-1)n_{\rm s}^2-2n_{\rm s}]/N$.
At $q_4=2$ the Rayleigh amplitude $p(c)=2ce^{-c^2}$ for $c\ge0$ attains~\eqref{eq:spatial-radius-variance-bound} and gives a Gaussian marginal at every site.

\subsection{Radius fluctuations for direct Fourier sampling}
Direct Fourier sampling has additional radius fluctuations because each frequency contributes either one or two real directions. For a symmetric probability $p(k)>0$ on the full Brillouin zone, direct sampling gives $G(k)=VC_0p(k)$. If $k\ne-k$ modulo the reciprocal lattice, $H^{(k)}=C^{-1/2}K^{(k)}C^{-1/2}$ has two eigenvalues $1/[2p(k)]$. A self-conjugate momentum gives one eigenvalue $1/p(k)$.
Writing $\mathcal S$ for the self-conjugate momenta gives
\begin{equation}
 \Tr H^{(k)}=\frac1{p(k)}\,,\qquad
 \Tr[(H^{(k)})^2]=\frac{1+\boldsymbol1_{\mathcal S}(k)}{2p(k)^2}\,.
 \label{eq:app-fourier-whitened-eigenvalues}
\end{equation}
Equation~\eqref{eq:app-radius-bound-proof} then gives
\begin{equation}
 \Var(Q_N)=2V+\frac1N\left(
 (q_4-1)V^2-2V+q_4\Var_k\!\left[\frac1{p(k)}\right]
 +\frac{q_4}{2}\sum_{k\in\mathcal S}\frac1{p(k)}
 \right)\,.
 \label{eq:app-fourier-radius-excess}
\end{equation}
Even for a flat spectrum the zero mode and, for even $L$, the Nyquist momenta make a positive contribution.
Equation~\eqref{eq:spatial-radius-variance-bound} is therefore strict at $q_4=2$ for a full positive Fourier spectrum.

\subsection{Conditional covariance and the amplitude optimization}
\label{app:amplitude-proofs}

At fixed frequency write $e_i=e(x_i)$ and $E_{ij} = e_{i}-e_j$.
The balanced phase assignments in Zhang's cosine moment formula~\cite[eq.~(12)]{Zhang:2026tss} give
\begin{equation}
 \begin{split}
 \E_b\prod_{i=1}^4\cos(k\cdot e_i+b)
 &=\frac18\bigl\{\cos[k\cdot(E_{14}+E_{23})]+\cos[k\cdot(E_{12}+E_{34})]+\cos[k\cdot(E_{12}+E_{43})]\bigr\}\,.
 \end{split}
 \label{eq:app-four-phase-identity}
\end{equation}
Multiplying by $\sigma_c^4q_4$ and grouping products of cosines gives~\eqref{eq:app-general-spatial-tensor}.
In the cosine ensemble the sampled frequencies determine the covariance before the phases and amplitudes are drawn. Let $\widehat R_N$ be the empirical cosine average and $\widehat C_N$ the field covariance conditional on all $N$ frequencies,
\begin{equation}
 \begin{gathered}
 \widehat R_N(\boldsymbol\delta)=\frac1N\sum_{j=1}^N\cos(k_j\cdot\boldsymbol\delta)\,,\qquad
 \widehat C_{N,ij}=C_0\widehat R_N(e_i-e_j)\,,\\
 \Var[\widehat R_N(\boldsymbol\delta)]
 =\frac1N\left(\frac{1+R(2\boldsymbol\delta)}2-R(\boldsymbol\delta)^2\right)\,.
 \end{gathered}
 \label{eq:app-rff-kernel-variance}
\end{equation}
The expression for $\Var(\widehat R_N)$ is the variance of random features built from pairs of sines and cosines, with feature dimension $2N$ in the convention of~\cite{Rahimi:2007features,Sutherland:2015rff}. At $q_4=2$, this kernel variance directly determines the residual paired cumulant in~\eqref{eq:quartic-null-spectral-variance},
\begin{equation}
 T_{iijj}=2\Var(\widehat C_{N,ij})\,,\qquad
 \sum_{i,j}T_{iijj}=2\E\|\widehat C_N-C\|_F^2\,.
 \label{eq:app-rff-field-connection}
\end{equation}
For an arbitrary $q_4\ge1$ contract the same tensor with two copies of $C^{-1}$.
With $H^{(k)}=C^{-1/2}K^{(k)}C^{-1/2}$ the result is
\begin{align}
 \Var(Q_N)-2n_{\rm s}
 &=\frac1N\left(\frac{q_4}{2}
 \left(\Var_k(\Tr H^{(k)})+2\E_k\Tr[(H^{(k)})^2]+n_{\rm s}^2\right)
 -n_{\rm s}^2-2n_{\rm s}\right)\nonumber\\
 &\ge\frac1N\left((q_4-1)n_{\rm s}^2-2n_{\rm s}
 +q_4\Var_k(\Tr H^{(k)})\right)\,.
 \label{eq:app-radius-bound-proof}
\end{align}
The lower bound follows from $2\Tr[(H^{(k)})^2]\ge(\Tr H^{(k)})^2$ and $\E\Tr H^{(k)}=n_{\rm s}$. The trace inequality also appears in frame moment bounds~\cite{Welch:1974bound,Haikin:2018frames}. At $q_4=2$ it gives~\eqref{eq:spatial-radius-variance-bound}.

At a fixed separation the amplitude law controls two departures from Gaussian fourth moments. To balance them, put $D_{\rm loc}=N\kappa_4(f_N(x))/C_0^2$ and $D_{\rm pair}=N\kappa_{2,2}(x,y)/C_0^2$. In terms of $s_\delta=R(2\boldsymbol\delta)$ and $\mathsf V_\delta=(1+s_\delta)/2-R(\boldsymbol\delta)^2$,
\begin{equation}
 D_{\rm loc}(q_4)=\frac32(q_4-2)\,,\qquad
 D_{\rm pair}(q_4;\boldsymbol\delta)=\frac{2+s_\delta}{2}(q_4-2)+2\mathsf V_\delta\,.
 \label{eq:app-pair-affine-functions}
\end{equation}
Both increase with $q_4$.
Their largest absolute value is minimized when $D_{\rm loc}=-D_{\rm pair}$, giving
\begin{equation}
 q_4^\star=2-\frac{4\mathsf V_\delta}{5+s_\delta}\,,\qquad
 \max\{|D_{\rm loc}(q_4^\star)|,|D_{\rm pair}(q_4^\star;\boldsymbol\delta)|\}=\frac{6\mathsf V_\delta}{5+s_\delta}\,.
 \label{eq:app-pair-sharp-optimizer}
\end{equation}
The inequalities $0\le\mathsf V_\delta\le(1+s_\delta)/2$ and $|s_\delta|\le1$ imply $4/3\le q_4^\star\le2$.
Any $q\ge1$ can be attained at fixed $\E c^2=1$ by choosing
\begin{equation}
 \mathbb P(c=0)=1-\frac1q\,,\qquad
 \mathbb P(c=\sqrt q)=\mathbb P(c=-\sqrt q)=\frac1{2q}\,,
 \qquad q\ge1\,.
 \label{eq:app-attaining-amplitude}
\end{equation}
For a real projection the conditional fourth moment is
\begin{equation}
 \E[(\boldsymbol w^TY)^4\mid k]=\frac{3q_4}{2}(\boldsymbol w^TK^{(k)}\boldsymbol w)^2\,.
 \label{eq:app-projected-phase-moment}
\end{equation}
Averaging over $k$ and subtracting the disconnected terms yields~\eqref{eq:projection-kurtosis-law}.
The compact ellipsoid $\boldsymbol w^TC\boldsymbol w=1$ contains a maximizer of $\rho$.
By Jensen's inequality the minimum of $\rho$ is one, attained by a projection onto a single site.
Convexity of the absolute value in~\eqref{eq:projection-kurtosis-law} gives
\begin{equation}
 \sup_{\boldsymbol w\ne0}|\gamma_{4,N}(\boldsymbol w)|
 =\frac3N\max\left\{
 \left|\frac{q_4}{2}-1\right|,
 \left|\frac{q_4\rho_\star}{2}-1\right|
 \right\}\,.
 \label{eq:app-uniform-minimax-endpoints}
\end{equation}
Balancing the two endpoint errors at $q_4=4/(1+\rho_\star)$ when this is at least one, and taking $q_4=1$ otherwise, yields~\eqref{eq:uniform-amplitude-minimax}.
The law~\eqref{eq:app-attaining-amplitude} attains the optimum in both branches.
Averaging over directions gives a bound that depends only on the dimension. Take a uniformly distributed unit vector $\boldsymbol\omega\in\mathbb R^{n_{\rm s}}$ independently of $k$. Its fourth moment gives
\begin{equation}
 \rho_\star\ge\E_{\boldsymbol\omega}\rho(C^{-1/2}\boldsymbol\omega)
 =\frac{\E_k\{(\Tr H^{(k)})^2+2\Tr[(H^{(k)})^2]\}}
 {n_{\rm s}(n_{\rm s}+2)}
 \ge\frac{2n_{\rm s}}{n_{\rm s}+2}\,.
 \label{eq:app-projection-dimension-bound}
\end{equation}
The numerator is at least $2\E_k[(\Tr H^{(k)})^2]\ge2n_{\rm s}^2$.
Both branches of~\eqref{eq:uniform-amplitude-minimax} increase with $\rho_\star$, which proves~\eqref{eq:uniform-fourth-error-floor}.

For a symmetric fourth tensor $T$, write $T[\boldsymbol w_1,\ldots,\boldsymbol w_4]$ for its multilinear contraction and set $P_T(\boldsymbol w)=T[\boldsymbol w,\boldsymbol w,\boldsymbol w,\boldsymbol w]$.
The uniform projection objective in~\eqref{eq:uniform-amplitude-minimax} uses the norm
\begin{equation}
 \|T\|_{4,C}=\sup_{\boldsymbol w\ne0}\frac{|P_T(\boldsymbol w)|}{(\boldsymbol w^TC\boldsymbol w)^2}\,.
 \label{eq:app-fourth-tensor-norm}
\end{equation}
Homogeneity and the triangle inequality follow from the supremum.
If the norm vanishes, the quartic form $P_T$ vanishes for every real vector.
The polarization identity then gives $T=0$:
\begin{equation}
 T[\boldsymbol w_1,\boldsymbol w_2,\boldsymbol w_3,\boldsymbol w_4]
 =\frac1{2^4\,4!}\sum_{\epsilon\in\{-1,1\}^4}
 \left(\prod_{i=1}^4\epsilon_i\right)
 P_T\!\left(\sum_{i=1}^4\epsilon_i \boldsymbol w_i\right)\,.
 \label{eq:app-fourth-polarization}
\end{equation}
In particular, matching all projected fourth cumulants is equivalent to matching the full fourth tensor, as used in~\eqref{eq:app-target-fourth-feasibility}.

\subsection{Spatial correlators on the embedded torus}
\label{app:embedded-predictions}
The embedded torus allows a direct comparison of the predicted covariance and paired cumulant with measurements at several separations. Figure~\ref{fig:spatial-cumulants} uses $N=16$ independent neurons on a periodic $16^2$ lattice. Each coordinate $x_\mu$ contributes the pair $(\cos(2\pi x_\mu/16),\sin(2\pi x_\mu/16))$ to $e(x)\in\R^4$. The frequency law is a mixture of centered isotropic Gaussians with standard deviations $\sigma_{k,1}=5.053427193613765$ and $\sigma_{k,2}=1.9002050977792333$. The first component has probability $\pi_{\rm mix}=0.8013785646741373$, and the field normalization is $\sigma_c=0.7126676290948498$. For two sites $h$ lattice spacings apart along one axis, $\boldsymbol\delta=e(x)-e(y)$ obeys $\|\boldsymbol\delta\|^2=4\sin^2(\pi h/16)$. The Gaussian characteristic function gives
\begin{equation}
 R(t\boldsymbol\delta)=\pi_{\rm mix} e^{-t^2\sigma_{k,1}^2\|\boldsymbol\delta\|^2/2}
 +(1-\pi_{\rm mix})e^{-t^2\sigma_{k,2}^2\|\boldsymbol\delta\|^2/2}\,.
 \label{eq:embedded-gaussian-transform}
\end{equation}
At $h=1$ the predicted covariance is $0.06745$.
For $q_4=1,2,3$, equation~\eqref{eq:spatial-kappa22} gives $N\kappa_{2,2}=-0.00695$, $0.05968$, and $0.12631$, respectively.
For $q_4=2$ the coincident cumulant vanishes, while $N\kappa_{2,2}=0.06449$ at the largest separation $h=8$.
The data for $q_4=2$ use an amplitude supported on the three values $0,\pm\sqrt2$.
The Rayleigh law yields the same fourth moments, with an exactly Gaussian marginal at each site.

Each amplitude law uses eight seeds of 12,000 field samples each.
At a given seed the laws share the same geometry draws.
Moments at each separation are averaged over sites.
For each seed we estimate the variance with a jackknife using 24 blocks.
We weight each seed estimate by the inverse of its variance.
We quote the larger of the propagated standard error and the standard error of the unweighted mean across seeds~\cite{Robinson:2026nnlf}.

\section{Conditional measurement and statistical analysis}
\label{app:4d-phi4}
\label{app:optimized-control-variate}
\label{app:estimator-cost}

\subsection{Field updates and observables}
\label{app:benchmark-updates}

In four dimensions define $b_0=4+m_0^2/2$ and $h_x=\sum_{y\sim x}\phi_y$.
The conditional action at site $x$ is $b_0\phi_x^2-h_x\phi_x+\lambda\phi_x^4$.
All production masses have $b_0>0$.
A local Gaussian proposal uses mean $h_x/(2b_0)$ and variance $1/(2b_0)$.
A reflection proposes $\phi_x'=h_x/b_0-\phi_x$.
Both accept with probability $\min\{1,\exp[-\lambda((\phi_x')^4-\phi_x^4)]\}$.
Each sweep set contains one Gaussian proposal sweep, two corrected reflection sweeps, and one update of the uniform mode.
One measurement follows every sweep set after thermalization.

The uniform-mode update and the conditional estimator use the same one-dimensional potential at fixed nonuniform field. For $\phi_x=u+\psi_x$, set $S_j=\sum_x\psi_x^j$ and write
\begin{equation}
 U_\psi(u)=\lambda Vu^4+B_\psi u^2+C_\psi u,\qquad
 B_\psi=m_0^2V/2+6\lambda S_2,\qquad C_\psi=4\lambda S_3\,.
\end{equation}
When $B_\psi>0$ the minimum $u_\star$ is unique and $U_\psi(u)\ge U_\psi(u_\star)+B_\psi(u-u_\star)^2$.
To update the uniform mode we draw $u$ from a Gaussian with mean $u_\star$ and variance $1/(2B_\psi)$, accepting with probability $\exp[-U_\psi(u)+U_\psi(u_\star)+B_\psi(u-u_\star)^2]$ until successful.
For $B_\psi\le0$ this step keeps $u$ fixed.
The branch depends only on $\psi$, so the transition preserves the conditional density for every background.
The smallest measured $B_\psi$ at $L=12,16,24,32$ were about $613$, $1632$, $8043$, and $24612$, respectively.
All stored primary backgrounds entered the rejection and quadrature branches for $B_\psi>0$.

The stored variables are $(u,S_2,S_3,q_{\min})$.
With $X_M=Lu$, the raw primitive vector is $\boldsymbol O_{\rm raw}=(X_M^2,X_M^4,q_{\min})^T$.
Integration of the conditional density gives $r_n=\int u^ne^{-U_\psi(u)}\dd u/\int e^{-U_\psi(u)}\dd u$ and $\boldsymbol O_{\rm cond}=(L^2r_2,L^4r_4,q_{\min})^T$.
For the sample mean $(y_2,y_4,y_p)$ of either vector we form
\begin{equation}
 \mu^2=\frac{4\sin^2(\pi/L)}{L^2y_2/y_p-1}\,,\qquad
 z=2L\operatorname{arsinh}(\mu/2)\,,\qquad
 g_R=z^4(3-y_4/y_2^2)\,.
 \label{eq:primitive-observable-map}
\end{equation}

For the joint condition~\eqref{eq:mixed-power-obstruction}, we use all $123{,}988{,}000$ raw measurements from the 200 production chains. At each bare mass we add the block mean of $X_M^2q_{\min}$ to the three raw primitive means. We average each primitive over the endpoint, form $\mathcal C_{0,\min}$ and $U_4$, and recompute both and their sum on every block or chain deletion. For the lower and higher bare mass at each volume, respectively, the sums are $0.03482(68)$ and $0.03305(68)$ at $L=12$, $0.03646(56)$ and $0.03041(75)$ at $L=16$, $0.0312(12)$ and $0.0254(13)$ at $L=24$, and $0.0325(12)$ and $0.0279(12)$ at $L=32$. Parentheses give one standard error from eight blocks per chain. The errors from deleting whole chains at $L=12$ are $0.00086$ and $0.00065$. The conversion from $X_M$ to $M$ cancels in these ratios.

The two endpoint masses determine the secant used to match at $z=3$ on each volume. At $L=12,16,24,32$ the conditional interpolation fractions are $0.5685$, $0.5276$, $0.1237$, and $0.3465$, and the secant slopes are $0.567$, $0.612$, $-2.055$, and $0.743$. The joint jackknife gives slope errors of $0.379$, $0.286$, $1.094$, and $1.273$ and retains the covariance between $z$ and $g_R$ at each endpoint. The $L=24$ interpolation assigns most of the weight to the lower endpoint.

For the alternate interpolation we form $U_{4,e}=g_e/(3z_e^4)$ at each conditional endpoint $e\in\{-,+\}$ and compute $3\cdot3^4[(1-t_{\rm int})U_{4,-}+t_{\rm int}U_{4,+}]$. Each deletion recomputes $z_e$, $g_e$, and $t_{\rm int}$ and evaluates both interpolants on the same retained blocks. The paired change in the $L=12$ to $32$ decrease is $-0.00934(473)$. Deleting whole chains gives $-0.00934(494)$.

A fit with a common slope pools information about the mass response across volumes. Let $s$ be the slope and let $(z_e,g_e)$, $e\in\{-,+\}$, denote the two endpoint estimates at each volume. We combine $g_e+s(3-z_e)$ by inverse variance weighting, including the covariance between $z_e$ and $g_e$.
Fixing $s=0.6$ gives $g_R(24,3)=5.3203(634)$, an $L=12$ to $32$ decrease of $0.5134(714)$, and $B=0.02405(631)$ in the logarithmic fit with a cutoff term.
A joint fit accounting for errors in both variables gives $s=0.493(222)$, a decrease of $0.5112(715)$ over the same volumes, and $B=0.02392(630)$.
Relative to the primary interpolation, the fitted common slope shifts the $L=24$ estimate by $-0.0862\pm0.0360$ using the paired error.
The $L=24$ to $32$ decrease changes from $0.1436\pm0.1005$ to $0.0546\pm0.0950$.

Each of the $1{,}600$ block deletions recomputes the affected endpoint covariance and weights and refits $s$ for the fitted response.
The jackknife gives the errors on the couplings and $s$ and retains the covariance between volumes induced by the shared fit.
The $B$ errors use the inverse normal matrix of the fit in $g_R$ with the full covariance across the four volumes, without residual rescaling.
Interpolation curvature remains unmeasured in both models with a shared slope.

\subsection{Paired estimator comparison}
\label{subsec:4d-estimator-comparison}
Using the same histories for the three estimators lets us compare statistical errors and test agreement of the matched couplings. Conditional integration is related to multihit measurements and to conditional averaging in lattice estimators~\cite{Parisi:1983hm,Luscher:2001up,Liu:1994gibbs,McKeague:2000rb}. The fitted Schwinger--Dyson comparator (SD24) uses a fixed polynomial basis with 24 controls. Control variates constructed from field identities can also be fitted with neural networks~\cite{Bhattacharya:2023pxx,Bedaque:2023ovz}. For each set of chains, we use coefficients fitted on a separate set of independent chains. At each deletion we refit the training scales and coefficients, remeasure the endpoint masses, and repeat the matching for each estimator. The two independent endpoint contributions to the joint jackknife covariance add, as in Eq.~\eqref{eq:paired-estimator-covariance}.

\begin{figure}[t]
\centering
\paperfigure[width=.94\linewidth]{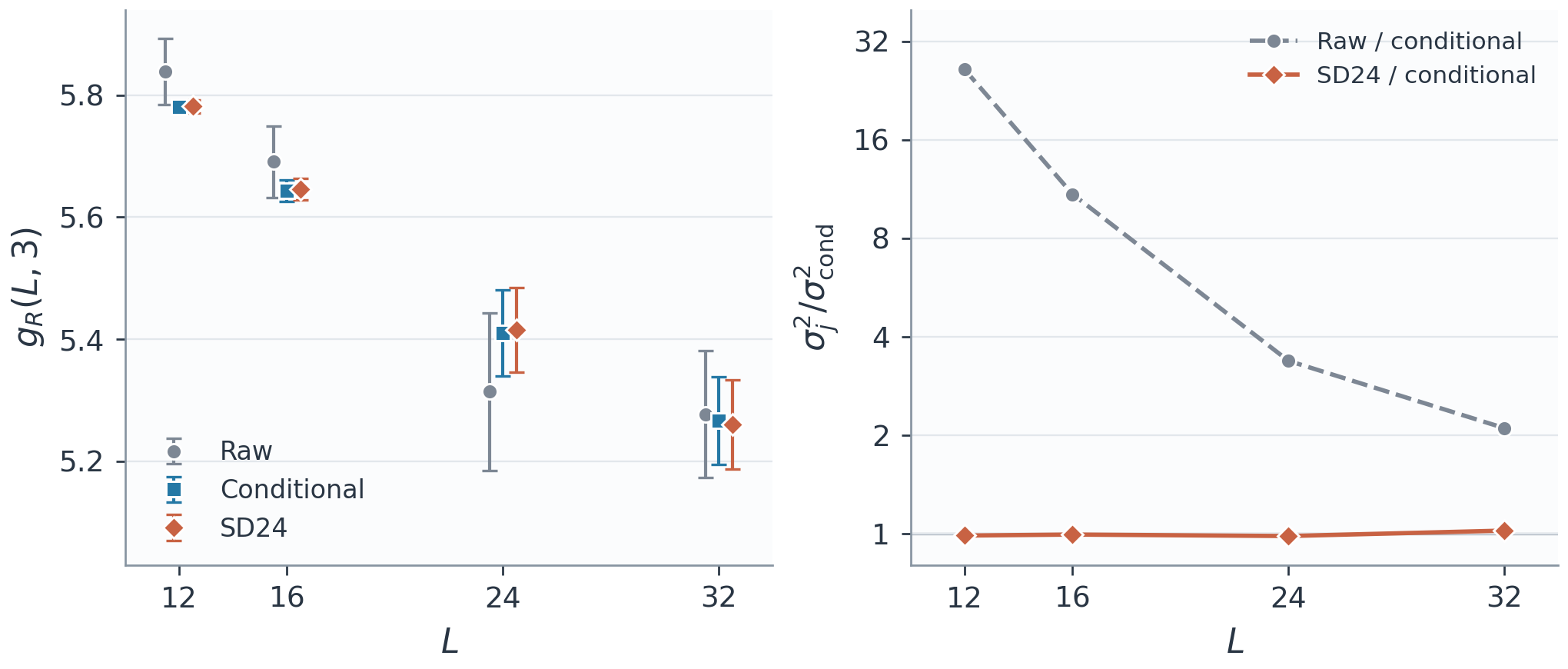}
\caption{Left, matched couplings from three estimators on the same histories.
Bars give marginal joint jackknife errors using eight blocks per chain.
Right, ratios of the raw and SD24 estimated variances to the conditional variance.
These ratios are point estimates.
In both panels $L$ counts sites per direction.}
\label{fig:4d-estimators}
\end{figure}

With eight blocks per chain, the ratios $\mathcal R$ of the raw variance to the conditional variance in Figure~\ref{fig:4d-estimators} are $26.2,10.9,3.37,2.10$ in increasing volume order.
The ratios $\mathcal Q$ of the SD24 variance to the conditional variance are $0.984,0.991,0.981,1.019$.
Subtracting the conditional estimates from the raw estimates gives differences of $+1.08$, $+0.92$, $-1.06$, and $+0.21$ paired standard errors.
The corresponding differences for SD24 are $+0.02$, $+1.28$, $+0.37$, and $-1.08$ paired standard errors.

For the conditional estimator, deleting whole chains in place of individual blocks increases the error by $3.6\%$ and $4.1\%$ for $L=24,32$ and decreases it by $33.5\%$ and $10.9\%$ for $L=12,16$.
Each endpoint at the two smaller volumes has eight independent chains.
Across the four blockings in Table~\ref{tab:4d-reblocking}, $\mathcal R$ ranges over $[24.5,69.2]$, $[9.89,12.3]$, $[2.92,3.44]$, and $[1.90,2.10]$, respectively.
Across those same blockings, $\mathcal Q$ ranges over $[0.904,1.026]$, $[0.989,1.065]$, $[0.964,1.095]$, and $[1.016,1.053]$~\cite{Robinson:2026nnlf}.

The recorded elapsed times for thermalization and measurement sum to about $1{,}225$ hours of chain time.
In a separate postprocessing benchmark using a single process and excluding file I/O, quadrature used $302.5$ CPU seconds and SD24 used $20.3$ CPU seconds including the coefficient fits and jackknife refits.

For one configuration, conditional averaging removes $\E[\Var(O\mid\psi)]$ from the variance of a scalar primitive $O$. The mode power $q_{\min}$ is unchanged, so it can still contribute to the uncertainty after mass matching. To assess its contribution, we propagated the joint primitive covariance through mass interpolation for both the raw and conditional estimators.
The resulting variances from the delta method agree with the nonlinear joint jackknife within $0.05\%$.
The diagonal $q_{\min}$ term accounts for $1.48\%$ of the variance of the conditional estimator of the matched coupling at $L=12$ and $0.107\%$ at $L=32$.
Including its signed cross terms gives $2.53\%$ and $0.129\%$, respectively.
The contribution from the mode power is small on these histories and decreases with $L$.
This decomposition is local to the chosen primitive observables.
It gives signed contributions to the variance and leaves any causal role for $S_3$ undetermined.
At $L=32$, the measured autocorrelation ranges are $3.92$--$4.61$ sweep sets for $S_3$, $1.95$--$2.26$ for $X_M^2$, $2.09$--$2.23$ for $q_{\min}$, and $0.78$--$0.82$ for $S_2$. At eight blocks per chain, the shortest production block spans $30{,}625$ sweep sets.
The ordering in~\eqref{eq:sd-conditional-covariance} for a single configuration applies to fixed coefficients.
The comparison of matched couplings also includes temporal covariance, coefficient fitting, and nonlinear mass matching.

\subsection{Controls of the four-dimensional implementation}
\label{sec:independent-validation}
The Gaussian control checks the production updates and the raw-moment analysis against a known propagator and a vanishing connected coupling. At $L=8$, $m_0^2=0.5$, and $\lambda=0$, the production binary was run on four independent chains of $100{,}000$ measurements after $5{,}000$ thermalization sweep sets. Eight blocks of $12{,}500$ measurements per chain enter the joint jackknife. The propagator has $G(p)^{-1}=\widehat p^2+m_0^2$ and $z_{\rm free}=8\log2$. Table~\ref{tab:free-validation} gives the results.
The two propagator estimates have correlation $0.326$ and joint squared residual $4.85$, corresponding to a nominal $p=0.089$ for two degrees of freedom.

\begin{table}[t]
\centering\small
\begin{tabular}{lrrr}
\toprule
Observable & Measurement & Exact & Difference/error\\
\midrule
$G(0)$ & $2.0083\pm0.0051$ & $2$ & $1.62$\\
$G(p_{\min})$ & $0.92273\pm0.00090$ & $0.9209914$ & $1.94$\\
Raw $g_R$ & $6.83\pm7.42$ & $0$ & $0.92$\\
$U_4$ from raw moments & $0.00243\pm0.00264$ & $0$ & $0.92$\\
\bottomrule
\end{tabular}
\caption{Checks in the free theory.
The Binder cumulant is formed directly from the raw second and fourth magnetization moments in each joint block deletion.
It shares the measurements with the raw coupling and supplies the same null evidence.}
\label{tab:free-validation}
\end{table}

The interacting Binder cumulant $U_4=g_R/(3z^4)$ is $0.0217$--$0.0238$ at $z=3$.
The free Binder uncertainty, $0.00264$, is about eight to nine times smaller than these central values; its coupling error at $z_{\rm free}\simeq5.55$ is $7.42$.
The direct Binder estimate and coupling use the same $32$ joint block deletions and provide the same null check at the free control mass.
In the Gaussian theory the conditional fourth cumulant vanishes algebraically, so this control does not independently test the interacting quadrature.
To check the interacting update, we compared local Metropolis and reflection sweeps with the same sweeps supplemented by an update of the uniform mode at $\lambda=0.4$.
Subtracting the estimates for the supplemented sweeps from those for the local sweeps gives differences in $(z,g_R)$ of $(-0.97,+0.19)$ standard errors at $(L,m_0^2)=(12,-0.6223)$ and $(-1.78,-1.51)$ at $(16,-0.6570)$.
The two update ensembles are independent and share the local implementation and conditional measurement.
Appendix~\ref{sup:reference-scan} reports a separate two-dimensional study in which HMC samples the network amplitudes at several choices of reference kernel.

\subsection{Conditional quadrature}

The two interacting update ensembles share the conditional measurement, so we check the integration accuracy separately. For each measured background, we evaluate the conditional moments with 80 Gauss--Legendre nodes on $u_\star\pm11/\sqrt{U_\psi''(u_\star)}$. Increasing to 160 nodes on $u_\star\pm16/\sqrt{U_\psi''(u_\star)}$ shifts the matched couplings by less than $4\times10^{-14}$. This comparison covers all $123{,}988{,}000$ primary and $3{,}000{,}000$ control measurements in 224 chains.
The free field accounts for $400{,}000$ control measurements.
For the interacting controls at $L=12$, the local sweeps give $600{,}000$ measurements and the sweeps supplemented by an update of the uniform mode give $1{,}200{,}000$.
At $L=16$ each algorithm gives $400{,}000$ measurements.
All measured backgrounds had $B_\psi>0$.
Adaptive integration over the full line agrees on 1,116 backgrounds chosen across the histories and at extrema.

\subsection{Schwinger--Dyson controls}

The fitted estimator adds controls with zero conditional mean to reduce noise in the raw moments. To construct them from the stored $(u,S_2,S_3,q_{\min})$ records, define $t_{\rm SD}=3Lu$ and $\mathcal U_\psi(t_{\rm SD})=U_\psi(t_{\rm SD}/(3L))$. The scaled potential has the form
\begin{align}
\begin{split}
 \mathcal U_\psi(t_{\rm SD})&=\alpha_{\rm SD} t_{\rm SD}^4+b_{\rm SD}(\psi) t_{\rm SD}^2+c_{\rm SD}(\psi) t_{\rm SD}\,,\qquad\alpha_{\rm SD}=\frac{\lambda}{81}\,,\\
 \quad b_{\rm SD}(\psi)&=\frac{m_0^2L^4/2+6\lambda S_2}{9L^2}\,,
 \qquad c_{\rm SD}(\psi)=\frac{4\lambda S_3}{3L}\,.
 \end{split}
 \label{eq:sd-uniform-potential}
\end{align}
For the probabilists' Hermite polynomials set $h_j=\operatorname{He}_j/\sqrt{j!}$.
Integration by parts with respect to $t_{\rm SD}$ gives
\begin{equation}
 \mathcal A_j(t_{\rm SD},\psi)=h_j'(t_{\rm SD})-\mathcal U_\psi'(t_{\rm SD})h_j(t_{\rm SD})\,,
 \qquad \E[\mathcal A_j\mid\psi]=0\,.
 \label{eq:sd-uniform-controls}
\end{equation}
The quartic term makes the boundary term vanish.
Set $\boldsymbol A_o=(\mathcal A_1,\mathcal A_3,\mathcal A_5,\mathcal A_7)$, $\boldsymbol A_e=(\mathcal A_0,\mathcal A_2,\mathcal A_4,\mathcal A_6)$, and $d_{\rm SD}(\psi)=b_{\rm SD}(\psi)-\tfrac12$.
Multiplication by a background function preserves zero conditional mean, giving the 24 controls
\begin{equation}
 \boldsymbol B_{\rm SD}=
 \left(\boldsymbol A_o,\ c_{\rm SD}(\psi)\boldsymbol A_e,\ d_{\rm SD}(\psi)\boldsymbol A_o,\
 c_{\rm SD}(\psi)^2\boldsymbol A_o,\ c_{\rm SD}(\psi) d_{\rm SD}(\psi)\boldsymbol A_e,\
 c_{\rm SD}(\psi)^3\boldsymbol A_e\right)^T\,.
 \label{eq:sd-uniform-basis}
\end{equation}
All 24 controls are even under $(u,\psi)\mapsto(-u,-\psi)$.

Take $\boldsymbol O=\boldsymbol O_{\rm raw}$.
Let $D_{\rm SD}$ contain the nonzero training standard deviations of the controls on its diagonal and $R_{\rm SD}$ be the training covariance of $D_{\rm SD}^{-1}\boldsymbol B_{\rm SD}$.
With ridge parameter $\varepsilon_{\rm ridge}=10^{-6}$, the coefficients and corrected measurements are
\begin{equation}
 \widehat F_{\rm SD}=
 D_{\rm SD}^{-1}(R_{\rm SD}+\varepsilon_{\rm ridge}I)^{-1}
 \widehat{\operatorname{Cov}}(D_{\rm SD}^{-1}\boldsymbol B_{\rm SD},\boldsymbol O)\,,
 \qquad
 \boldsymbol O_{\rm SD}=\boldsymbol O-\widehat F_{\rm SD}^T\boldsymbol B_{\rm SD}\,.
 \label{eq:sd-ridge-fit}
\end{equation}
We center the training covariances and use the exact zero population mean for each control in evaluation.

At each mass endpoint we divide the independent chains into two folds by index parity, with $4,4,13,29$ chains per fold at $L=12,16,24,32$, respectively.
Each fold is evaluated with coefficients trained on the other and both enter the endpoint mean.
Each jackknife deletion refits the affected scales and coefficients before recomputing the moments, mass, and matched coupling.
Smaller nested bases and ridge parameters $10^{-4},10^{-2}$ give the sensitivity checks in~\cite{Robinson:2026nnlf}.

For fixed coefficients $\widehat F_{\rm SD}$, the zero conditional means of the controls give $\E[\boldsymbol O_{\rm SD}\mid\psi]=\boldsymbol O_{\rm cond}$.
The law of total covariance then gives
\begin{equation}
 \operatorname{Cov}(\boldsymbol O_{\rm SD})
 =\operatorname{Cov}(\boldsymbol O_{\rm cond})
 +\E\!\left[\operatorname{Cov}(\boldsymbol O_{\rm SD}\mid\psi)\right]\,.
 \label{eq:sd-conditional-covariance}
\end{equation}
The residual matrix is positive semidefinite.
This orders the variances for fixed linear combinations on one equilibrium configuration.
For the observable at matched mass we use the paired jackknife below, which includes temporal correlations, coefficient fitting, and the nonlinear dependence on the moments.

\subsection{Joint errors and sensitivity calculations}
\label{app:statistical-details}

The estimator comparisons use paired differences because all three estimates come from the same configurations. At fixed $L$, order the matched estimates as $\widehat{\boldsymbol g}=(\widehat g_{\rm raw},\widehat g_{\rm cond},\widehat g_{\rm SD24})^T$. At mass endpoint $e\in\{-,+\}$ let $\widehat{\boldsymbol g}^{(-e,j)}$ be the estimate with block $j$ removed from all three estimators and the other endpoint fixed. Averaging these deletions over the $n_{{\rm blk},e}$ blocks gives $\overline{\boldsymbol g}^{(-e)}$. The covariance is
\begin{equation}
 \widehat\Sigma_g=
 \sum_{e\in\{-,+\}}\frac{n_{{\rm blk},e}-1}{n_{{\rm blk},e}}
 \sum_{j=1}^{n_{{\rm blk},e}}
 \left(\widehat{\boldsymbol g}^{(-e,j)}
       -\overline{\boldsymbol g}^{(-e)}\right)
 \left(\widehat{\boldsymbol g}^{(-e,j)}
       -\overline{\boldsymbol g}^{(-e)}\right)^T\,.
 \label{eq:paired-estimator-covariance}
\end{equation}
The endpoint contributions add because the ensembles are independent.
The variance of a paired difference between estimators $i$ and $j$ is $(\widehat\Sigma_g)_{ii}+(\widehat\Sigma_g)_{jj}-2(\widehat\Sigma_g)_{ij}$.

Table~\ref{tab:4d-reblocking} gives the raw and conditional standard errors for four block lengths.

\begin{table}[t]
\centering
\small
\setlength{\tabcolsep}{4pt}
\begin{tabular}{rcccc}
\toprule
& \multicolumn{4}{c}{Blocks per chain}\\
$L$ & 8 & 4 & 2 & 1\\
\midrule
12 & $(5.440,1.062)$ & $(5.242,1.021)$ & $(5.222,1.054)$ & $(5.874,0.706)$\\
16 & $(5.827,1.765)$ & $(5.180,1.647)$ & $(4.867,1.490)$ & $(5.523,1.573)$\\
24 & $(12.864,7.008)$ & $(13.768,7.428)$ & $(13.160,7.268)$ & $(12.398,7.260)$\\
32 & $(10.438,7.207)$ & $(10.491,7.251)$ & $(10.346,7.162)$ & $(10.340,7.502)$\\
\bottomrule
\end{tabular}
\caption{%
Paired raw and conditional standard errors, $(100\sigma_{\rm raw},100\sigma_{\rm cond})$, after mass matching.
One block per chain amounts to deleting an independent chain.
The numbers of chains per endpoint are $8,8,26,58$ at the four volumes.%
}
\label{tab:4d-reblocking}
\end{table}

For the secondary error prescription, the marginal standard errors $\sigma_{g_\pm}$ and $\sigma_{z_\pm}$ at each endpoint are each the larger of the jackknife estimate and the estimate from variation across chains.
Maximizing the linearized interpolation variance over the unknown correlations between mass and coupling at each endpoint gives, with $s_{\rm int}=(g_+-g_-)/(z_+-z_-)$ and $t_{\rm int}$ from~\eqref{eq:4d-mass-interpolation},
\begin{equation}
 \sigma_{\rm env}^2=
 \bigl(|1-t_{\rm int}|\sigma_{g_-}+|(1-t_{\rm int})s_{\rm int}|\sigma_{z_-}\bigr)^2
 +\bigl(|t_{\rm int}|\sigma_{g_+}+|t_{\rm int}s_{\rm int}|\sigma_{z_+}\bigr)^2\,.
 \label{eq:4d-interpolation-envelope}
\end{equation}
The primary jackknife retains the measured covariance between mass and coupling.
Both prescriptions quantify statistical error under linear interpolation.

We estimate autocorrelations by a fast Fourier transform, summing to the first lag $W_O\ge6\tau_{\rm int}(O)$, capped at $\min(N_{\rm meas}/4,20000)$ for $N_{\rm meas}$ measurements (see also~\cite{Wolff:2003sm}).

With two masses per volume the curvature in~\eqref{eq:4d-interpolation-remainder} remains undetermined. Curvatures $|g_R''(z_\dagger)|$ of about $30$, $9$, $107$, and $51$ would each give a bias of one primary standard error, in increasing volume order. The leading difference between the two interpolants is $c_L[(20/9)g_R(3)-(8/3)g_R'(3)]$, obtained by differentiating $g_R(z)[(3/z)^4-1]$ twice at $z=3$. At $L=16$ the measured secant and matched coupling give $0.0209$. Estimating the mass response by reweighting would require applying $\exp[-\Delta m_0^2(Vu^2+S_2)/2]$ separately to each configuration for a mass shift $\Delta m_0^2$.

In the logarithmic fit with an $L^{-2}$ term, the correlation between the coefficients $B$ and $D$ is $0.968$. Omitting $L=12$ gives $B=0.0163(285)$ with zero residual degrees of freedom. With all four volumes, deleting whole chains or using the secondary envelope gives $B=0.02106(640)$ or $0.02103(669)$, respectively. Converting to $g_{\rm SM}$ with Eq.~\eqref{eq:4d-mass-scheme-conversion} rescales each coupling and its error on the same trajectory. The one- and two-loop fits then give $\chi^2=0.54$ and $0.33$ for three degrees of freedom, and the logarithmic fit with free slope gives $B=0.0182(16)$. A fit with $L^{-2}$ and $L^{-4}$ terms only still gives $\chi^2=0.11$ for one degree of freedom. The matched values resolve a decrease over the measured interval. The fits allow different asymptotic laws.

\section{Checks of the correlated parameter measure}
\label{app:auxiliary-checks}

The four-dimensional benchmark samples field coordinates with the updates in Appendix~\ref{app:4d-phi4}. Here we use HMC to sample the correlated parameter density of Section~\ref{sec:exact-latent} and compare observables at fixed scalar action as we vary the preconditioner.

\subsection{Sampling and uncertainty estimates}
\label{sup:scope}

For the readout $\phi=A\theta$, $A=K_{\rm ref}^{-1/2}$, define $\Delta S(\phi)=S(\phi)-\tfrac12\phi^TK_{\rm ref}\phi$.
Up to a constant, the parameter action and its gradient at $\phi=A\theta$ are
\begin{equation}
 S_\theta=\tfrac12\|\theta\|^2+\Delta S(A\theta)\,,
 \qquad
 \nabla_\theta S_\theta=\theta+A^T\nabla_\phi\Delta S\,.
 \label{sup:latent-action}
\end{equation}
HMC in $\theta$ refreshes unit Gaussian momenta $\pi_\theta$.
The canonical change of variables $\pi_\theta=A^T\pi_\phi$ gives the Hamiltonian in field coordinates,
\begin{equation}
 \mathcal H(\phi,\pi_\phi)=S(\phi)+\tfrac12\pi_\phi^TK_{\rm ref}^{-1}\pi_\phi\,,
 \qquad \pi_\phi\sim\mathcal N(0,K_{\rm ref})\,.
 \label{eq:aux-preconditioning}
\end{equation}
For translation-invariant $K_{\rm ref}$ this mass matrix implements Fourier acceleration~\cite{Batrouni:1985jn}. For a translation-invariant Gaussian target with precision eigenvalues $K(p)$, the squared frequency of HMC mode $p$ is $K(p)/K_{\rm ref}(p)$. Choosing $K_{\rm ref}(p)=K(p)$ makes all frequencies equal, which motivates using the reference kernel as a preconditioner for an interacting target. The reference-mass scan below compares equilibrium observables at fixed action. An efficiency comparison would additionally require measuring the computational cost per effectively independent sample.

We use leapfrog integration and accept with probability $\min(1,e^{-\Delta\mathcal H})$~\cite{Duane:1987de}.
Adaptation is confined to the 5,000 thermalization trajectories of each of four independent chains per parameter choice.
Each chain's nonlinear observables are recomputed from jointly resampled primitive moments.
For chain estimates $\widehat O_r$ and block jackknife errors $s_r$, the mean and its adopted variance are
\begin{equation}
 \widehat O_{\rm av}=\frac14\sum_{r=1}^4\widehat O_r\,,
 \qquad
 \sigma_{\rm av}^2=\max\left\{
 \frac1{16}\sum_{r=1}^4s_r^2,\,
 \frac1{12}\sum_{r=1}^4(\widehat O_r-\widehat O_{\rm av})^2,\,10^{-28}\right\}\,.
 \label{sup:auxiliary-errors}
\end{equation}
The first term propagates the variances estimated within each chain, the second estimates the variance of the mean from four chains, and the last is a numerical floor.
We use the resulting standard errors for the nominal Gaussian comparisons below.

With normalized autocorrelation $\rho_O(\ell)$, we use $\tau_{\rm int}(O)=\tfrac12+\sum_{\ell=1}^{W_O}\rho_O(\ell)$ in trajectory units.

\subsection{Varying the reference mass in two dimensions}
\label{sup:reference-scan}

For the two-dimensional scalar action, we set $\lambda=1$, $m_0^2=-3.84$, and $L=16,24,32$.
The Fourier mass matrix is $K_{\rm ref}(p)=\widehat p^2+m_{\rm ref}^2$, with $\widehat p^2=4\sum_{\alpha=1}^2\sin^2(p_\alpha/2)$ and $m_{\rm ref}^2=0.25,0.5,1,2,4,8$.
Each chain has 180,000 production trajectories of length $1.6$, a global $\mathbb Z_2$ flip with probability $1/2$, and sixty blocks of 3,000 trajectories.

We measure the second moment averaged over sites, $\langle|M|\rangle$, $G(0)=V\langle M^2\rangle$, and $G(p_{\min})$ averaged over the two lowest momenta along the positive coordinate axes.
The derived observables are
\begin{align}
\begin{split}
 &\chi_{\rm abs}=V\bigl(\langle M^2\rangle-\langle|M|\rangle^2\bigr)\,,\qquad
 U_4=1-\frac{\langle M^4\rangle}{3\langle M^2\rangle^2}\,,\\
 &\xi=\frac{\sqrt{\max\{G(0)/G(p_{\min})-1,0\}}}{2\sin(\pi/L)}\,.
\end{split}
\end{align}
We recompute these quantities after each block deletion before combining the four chains.

\begin{figure}[t]
\centering
\paperfigure[width=.68\linewidth]{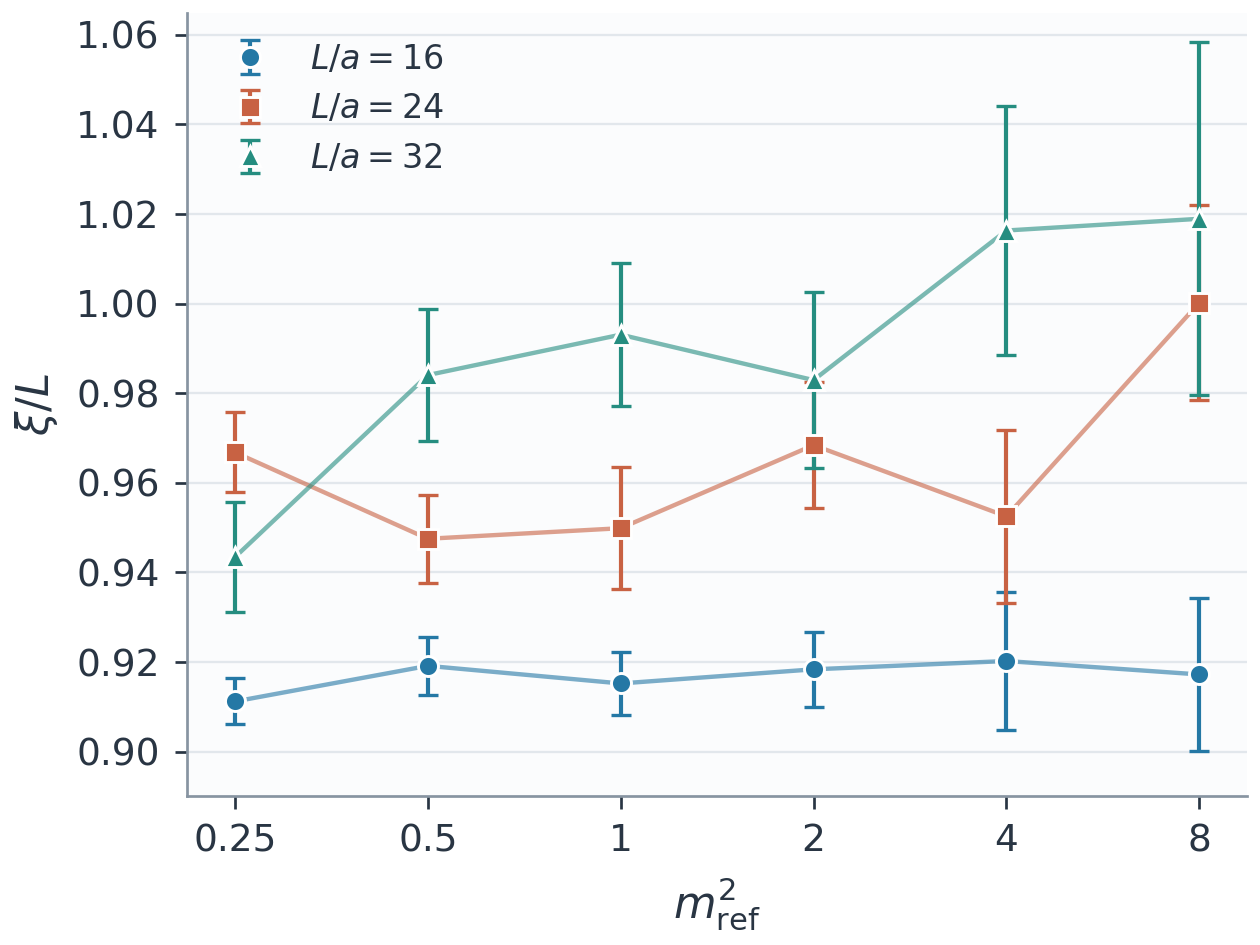}
\caption{Ratio of the correlation length to the box size for six reference masses.
The legend gives the number of sites per side, denoted $L$ in the text.
Bars give one standard error from the four chains, as in~\eqref{sup:auxiliary-errors}.
The low point at $L=32$, $m_{\rm ref}^2=0.25$ drives the trend in the fit to all six masses.}
\label{fig:reference-kernel}
\end{figure}

At $L=32$, the correlation length is of order the box size (Figure~\ref{fig:reference-kernel}), making the scan sensitive to how well the longest wavelengths are sampled.
We fit each of the six observables $\langle V^{-1}\sum_x\phi_x^2\rangle$, $\langle|M|\rangle$, $\chi_{\rm abs}$, $U_4$, $\xi/L$, and $G(p_{\min})$ linearly in $\log m_{\rm ref}^2$ with a free intercept and weights given by the inverse variances.
The slope magnitudes span $2.67$--$3.01$ nominal standard errors at $L=32$ and reach at most $0.75$ and $1.09$ at $L=16,24$.
The six observables share histories.
For $\xi/L$, the two-sided nominal Gaussian probability at $L=32$ is $0.00260$, or $0.0467$ after Holm adjustment across the eighteen fits~\cite{Holm:1979}.
Dropping the $m_{\rm ref}^2=0.25$ point reduces the six slope magnitudes at $L=32$ to $0.74$--$1.10$ standard errors.

At $L=32$ the $m_{\rm ref}^2=0.25$ setting gives $\xi/L=0.9434(123)$, and the inverse-variance average of the other five settings is $0.9915(87)$. Their difference is $-0.0481(151)$ using the adopted errors. The propagated within-chain error of $0.01228$ sets the error on the low point in Eq.~\eqref{sup:auxiliary-errors}, compared with a between-chain estimate of $0.00842$. The comparison was selected after examining the scan, and the six observables share histories.

The largest estimated $\tau_{\rm int}(|M|)$ is $570.9$ trajectories at $(L,m_{\rm ref}^2)=(32,8)$. The block and thermalization lengths are $5.3$ and $8.8$ times that estimate. At the discrepant setting $(32,0.25)$, the four estimates range from $78.7$ to $95.1$ trajectories, so the same lengths are $31.5$ and $52.6$ times the largest estimate there. Its mean acceptance is $0.7874$, with mean leapfrog step sizes of $0.145$ to $0.160$, $10$--$11$ steps per trajectory, and zero nonfinite production proposals. Global sign flips leave $|M|$ and the other even observables unchanged. Calibrating the nominal tail probabilities and identifying the source of the discrepancy would require the underlying chain histories.

\clearpage
\renewcommand{\baselinestretch}{1}
\bibliographystyle{JHEP}
\bibliography{refs_revision}

@article{Ferko:2026ken,
    author = "Ferko, Christian and Halverson, James and Jejjala, Vishnu and Robinson, Brandon",
    title = "{Topological effects in neural network field theory}",
    journal = "JHEP",
    volume = "09",
    pages = "232",
    year = "2026",
    doi = "10.1007/JHEP09(2026)232",
    eprint = "2604.02313",
    archivePrefix = "arXiv",
    primaryClass = "hep-th"
}

@article{Zhang:2026tss,
    author = "Zhang, Zhengkang",
    title = "{Optimal architecture and fundamental bounds in neural network field theory}",
    journal = "Phys. Rev. D",
    volume = "114",
    pages = "L061704",
    year = "2026",
    doi = "10.1103/4fzf-tpsv",
    eprint = "2604.27050",
    archivePrefix = "arXiv",
    primaryClass = "hep-th"
}

@article{Aizenman:2019yuo,
    author = "Aizenman, Michael and Duminil-Copin, Hugo",
    title = "{Marginal triviality of the scaling limits of critical 4D Ising and $\phi_4^4$ models}",
    eprint = "1912.07973",
    archivePrefix = "arXiv",
    primaryClass = "math-ph",
    doi = "10.4007/annals.2021.194.1.3",
    journal = "Annals Math.",
    volume = "194",
    number = "1",
    pages = "163--235",
    year = "2021"
}

@article{Albergo:2019eim,
    author = "Albergo, M. S. and Kanwar, G. and Shanahan, P. E.",
    title = "{Flow-based generative models for Markov chain Monte Carlo in lattice field theory}",
    eprint = "1904.12072",
    archivePrefix = "arXiv",
    primaryClass = "hep-lat",
    reportNumber = "MIT-CTP/5114",
    doi = "10.1103/PhysRevD.100.034515",
    journal = "Phys. Rev. D",
    volume = "100",
    number = "3",
    pages = "034515",
    year = "2019"
}

@article{Albandea:2023flows,
    author = "Albandea, David and Del Debbio, Luigi and Hern{\'a}ndez, Pilar and Kenway, Richard and Marsh Rossney, Joe and Ramos, Alberto",
    title = "{Learning trivializing flows}",
    journal = "Eur. Phys. J. C",
    volume = "83",
    pages = "676",
    year = "2023",
    doi = "10.1140/epjc/s10052-023-11838-8",
    eprint = "2302.08408",
    archivePrefix = "arXiv",
    primaryClass = "hep-lat"
}

@article{Batrouni:1985jn,
    author = "Batrouni, G. G. and Katz, G. R. and Kronfeld, Andreas S. and Lepage, G. P. and Svetitsky, B. and Wilson, K. G.",
    title = "{Langevin Simulations of Lattice Field Theories}",
    reportNumber = "CLNS-85/651",
    doi = "10.1103/PhysRevD.32.2736",
    journal = "Phys. Rev. D",
    volume = "32",
    pages = "2736",
    year = "1985"
}

@article{Demirtas:2023fir,
    author = "Demirtas, Mehmet and Halverson, James and Maiti, Anindita and Schwartz, Matthew D. and Stoner, Keegan",
    title = "{Neural network field theories: non-Gaussianity, actions, and locality}",
    eprint = "2307.03223",
    archivePrefix = "arXiv",
    primaryClass = "hep-th",
    doi = "10.1088/2632-2153/ad17d3",
    journal = "Mach. Learn. Sci. Tech.",
    volume = "5",
    number = "1",
    pages = "015002",
    year = "2024"
}

@article{Duane:1987de,
    author = "Duane, S. and Kennedy, A. D. and Pendleton, B. J. and Roweth, D.",
    title = "{Hybrid Monte Carlo}",
    doi = "10.1016/0370-2693(87)91197-X",
    journal = "Phys. Lett. B",
    volume = "195",
    number = "2",
    pages = "216--222",
    year = "1987"
}

@article{Halliday:1994wavelet,
    author = {Halliday, I. G. and Sur{\'a}nyi, P.},
    title = "{Simulation of field theories in wavelet representation}",
    journal = "Nucl. Phys. B",
    volume = "436",
    pages = "414--427",
    year = "1995",
    doi = "10.1016/0550-3213(94)00443-I",
    eprint = "hep-lat/9407010",
    archivePrefix = "arXiv"
}

@article{Ferko:2026axm,
    author = "Ferko, Christian and Halverson, James and Mutchler, Aaron",
    title = "{Universality of Neural Network Field Theory}",
    eprint = "2601.14453",
    archivePrefix = "arXiv",
    primaryClass = "hep-th",
    month = "1",
    year = "2026"
}

@article{Ferko:2026luj,
    author = "Ferko, Christian and Mutchler, Aaron",
    title = "{Neural Network Field Theory at Finite Width}",
    eprint = "2608.21588",
    archivePrefix = "arXiv",
    primaryClass = "hep-th",
    month = "8",
    year = "2026"
}

@article{Frank:2025zuk,
    author = "Frank, Samuel and Halverson, James and Maiti, Anindita and Ruehle, Fabian",
    title = "{Fermions and supersymmetry in neural network field theories}",
    eprint = "2511.16741",
    archivePrefix = "arXiv",
    primaryClass = "hep-th",
    doi = "10.1088/2632-2153/ae98e2",
    journal = "Mach. Learn. Sci. Tech.",
    volume = "7",
    number = "4",
    pages = "045070",
    year = "2026"
}

@article{Halverson:2020trp,
    author = "Halverson, James and Maiti, Anindita and Stoner, Keegan",
    title = "{Neural Networks and Quantum Field Theory}",
    eprint = "2008.08601",
    archivePrefix = "arXiv",
    primaryClass = "cs.LG",
    doi = "10.1088/2632-2153/abeca3",
    journal = "Mach. Learn. Sci. Tech.",
    volume = "2",
    number = "3",
    pages = "035002",
    year = "2021"
}

@article{Halverson:2021aot,
    author = "Halverson, James",
    title = "{Building Quantum Field Theories Out of Neurons}",
    eprint = "2112.04527",
    archivePrefix = "arXiv",
    primaryClass = "hep-th",
    month = "12",
    year = "2021"
}

@article{Harvey:2026iqd,
    author = "Harvey, Thomas R.",
    title = "{What Neural Network Field Theory Can and Cannot Realise on a Computer}",
    eprint = "2608.21523",
    archivePrefix = "arXiv",
    primaryClass = "hep-th",
    month = "8",
    year = "2026"
}

@article{Luscher:1987ay,
    author = {L{\"u}scher, M. and Weisz, P.},
    title = "{Scaling Laws and Triviality Bounds in the Lattice $\phi^4$ Theory. 1. One Component Model in the Symmetric Phase}",
    reportNumber = "DESY-87-017",
    doi = "10.1016/0550-3213(87)90177-5",
    journal = "Nucl. Phys. B",
    volume = "290",
    pages = "25--60",
    year = "1987"
}

@article{Luscher:2009eq,
    author = {L{\"u}scher, Martin},
    title = "{Trivializing maps, the Wilson flow and the HMC algorithm}",
    eprint = "0907.5491",
    archivePrefix = "arXiv",
    primaryClass = "hep-lat",
    reportNumber = "CERN-PH-TH-2009-118",
    doi = "10.1007/s00220-009-0953-7",
    journal = "Commun. Math. Phys.",
    volume = "293",
    pages = "899--919",
    year = "2010"
}

@article{Weisz:2010xx,
    author = "Weisz, Peter and Wolff, Ulli",
    title = "{Triviality of $\phi^4_4$ theory: small volume expansion and new data}",
    eprint = "1012.0404",
    archivePrefix = "arXiv",
    primaryClass = "hep-lat",
    reportNumber = "HU-EP-10, MPP-2010-160, SFB-CPP-10-127",
    doi = "10.1016/j.nuclphysb.2011.01.006",
    journal = "Nucl. Phys. B",
    volume = "846",
    pages = "316--337",
    year = "2011"
}

@article{Wilson:1974sk,
    author = "Wilson, Kenneth G.",
    editor = "Taylor, J. C.",
    title = "{Confinement of Quarks}",
    reportNumber = "CLNS-262",
    doi = "10.1103/PhysRevD.10.2445",
    journal = "Phys. Rev. D",
    volume = "10",
    pages = "2445--2459",
    year = "1974"
}

@article{Wolff:2009ke,
    author = "Wolff, Ulli",
    title = "{Precision check on triviality of $\phi^4$ theory by a new simulation method}",
    eprint = "0902.3100",
    archivePrefix = "arXiv",
    primaryClass = "hep-lat",
    reportNumber = "HU-EP-09-04, SFB-CPP-09-20",
    doi = "10.1103/PhysRevD.79.105002",
    journal = "Phys. Rev. D",
    volume = "79",
    pages = "105002",
    year = "2009"
}

@InProceedings{Yaida:2019sjo,
  title = 	 {Non-{G}aussian processes and neural networks at finite widths},
  author =       {Yaida, Sho},
  booktitle = 	 {Proceedings of The First Mathematical and Scientific Machine Learning Conference},
  pages = 	 {165--192},
  year = 	 {2020},
  editor = 	 {Lu, Jianfeng and Ward, Rachel},
  volume = 	 {107},
  series = 	 {Proceedings of Machine Learning Research},
  month = 	 {20--24 Jul},
  publisher =    {PMLR},
  url = 	 {https://proceedings.mlr.press/v107/yaida20a.html},
  eprint = "1910.00019",
  archivePrefix = "arXiv",
  primaryClass = "stat.ML",
}

@article{Liu:1994gibbs,
    author = "Liu, Jun S. and Wong, Wing Hung and Kong, Augustine",
    title = "{Covariance structure of the Gibbs sampler with applications to the comparisons of estimators and augmentation schemes}",
    journal = "Biometrika",
    volume = "81",
    number = "1",
    pages = "27--40",
    year = "1994",
    doi = "10.1093/biomet/81.1.27"
}

@article{McKeague:2000rb,
    author = "McKeague, Ian W. and Wefelmeyer, Wolfgang",
    title = "{Markov chain Monte Carlo and Rao--Blackwellization}",
    journal = "J. Statist. Plann. Inference",
    volume = "85",
    number = "1-2",
    pages = "171--182",
    year = "2000",
    doi = "10.1016/S0378-3758(99)00079-8"
}

@article{Luscher:2001up,
    author = {L{\"u}scher, Martin and Weisz, Peter},
    title = "{Locality and exponential error reduction in numerical lattice gauge theory}",
    eprint = "hep-lat/0108014",
    archivePrefix = "arXiv",
    journal = "JHEP",
    volume = "09",
    pages = "010",
    year = "2001",
    doi = "10.1088/1126-6708/2001/09/010"
}

@article{Bhattacharya:2023pxx,
    author = "Bhattacharya, Tanmoy and Lawrence, Scott and Yoo, Jun-Sik",
    title = "{Control variates for lattice field theory}",
    eprint = "2307.14950",
    archivePrefix = "arXiv",
    primaryClass = "hep-lat",
    journal = "Phys. Rev. D",
    volume = "109",
    number = "3",
    pages = "L031505",
    year = "2024",
    doi = "10.1103/PhysRevD.109.L031505"
}

@article{Bedaque:2023ovz,
    author = "Bedaque, Paulo F. and Oh, Hyunwoo",
    title = "{Leveraging neural control variates for enhanced precision in lattice field theory}",
    eprint = "2312.08228",
    archivePrefix = "arXiv",
    primaryClass = "hep-lat",
    journal = "Phys. Rev. D",
    volume = "109",
    number = "9",
    pages = "094519",
    year = "2024",
    doi = "10.1103/PhysRevD.109.094519"
}

@article{Brillinger:1969conditioning,
    author = "Brillinger, David R.",
    title = "{The calculation of cumulants via conditioning}",
    journal = "Ann. Inst. Statist. Math.",
    volume = "21",
    pages = "215--218",
    year = "1969",
    doi = "10.1007/BF02532246"
}

@article{Eckart:1936rank,
    author = "Eckart, Carl and Young, Gale",
    title = "{The approximation of one matrix by another of lower rank}",
    journal = "Psychometrika",
    volume = "1",
    pages = "211--218",
    year = "1936",
    doi = "10.1007/BF02288367"
}

@article{Mardia:1970kurtosis,
    author = "Mardia, K. V.",
    title = "{Measures of multivariate skewness and kurtosis with applications}",
    journal = "Biometrika",
    volume = "57",
    number = "3",
    pages = "519--530",
    year = "1970",
    doi = "10.1093/biomet/57.3.519"
}

@article{Lu:2023finite,
    author = "Lu, Chi-Ken",
    title = "{Bayesian inference with finitely wide neural networks}",
    eprint = "2303.02859",
    archivePrefix = "arXiv",
    primaryClass = "cond-mat.dis-nn",
    journal = "Phys. Rev. E",
    volume = "108",
    number = "1",
    pages = "014311",
    year = "2023",
    doi = "10.1103/PhysRevE.108.014311"
}

@inproceedings{Sutherland:2015rff,
    author = "Sutherland, Danica J. and Schneider, Jeff",
    title = "{On the Error of Random Fourier Features}",
    booktitle = "{Proceedings of the 31st Conference on Uncertainty in Artificial Intelligence}",
    pages = "862--871",
    year = "2015",
    eprint = "1506.02785",
    archivePrefix = "arXiv",
    primaryClass = "cs.LG",
    url = "https://www.auai.org/uai2015/proceedings/papers/168.pdf"
}

@article{Holm:1979,
  author = {Holm, Sture},
  title = {A Simple Sequentially Rejective Multiple Test Procedure},
  journal = {Scandinavian Journal of Statistics},
  volume = {6},
  number = {2},
  pages = {65--70},
  year = {1979},
  url = {https://www.jstor.org/stable/4615733}
}

@article{Welch:1974bound,
    author = "Welch, L. R.",
    title = "{Lower bounds on the maximum cross correlation of signals (Corresp.)}",
    journal = "IEEE Trans. Inf. Theory",
    volume = "20",
    number = "3",
    pages = "397--399",
    year = "1974",
    doi = "10.1109/TIT.1974.1055219"
}

@inproceedings{Haikin:2018frames,
    title={Frame moments and {Welch} bound with erasures},
    author={Haikin, Marina and Zamir, Ram and Gavish, Matan},
    booktitle={2018 IEEE International Symposium on Information Theory (ISIT)},
    pages={2057--2061},
    organization={IEEE},
    eprint = "1801.04548",
    archivePrefix = "arXiv",
    primaryClass = "cs.IT",
    year = "2018"
}

@article{Lebowitz:1974ghs,
    author = "Lebowitz, Joel L.",
    title = "{GHS and other inequalities}",
    journal = "Commun. Math. Phys.",
    volume = "35",
    number = "2",
    pages = "87--92",
    year = "1974",
    doi = "10.1007/BF01646608"
}

@article{Simon:1973yz,
    author = "Simon, Barry and Griffiths, Robert B.",
    title = "{The $(\phi^4)_2$ field theory as a classical Ising model}",
    journal = "Commun. Math. Phys.",
    volume = "33",
    number = "2",
    pages = "145--164",
    year = "1973",
    doi = "10.1007/BF01645626"
}

@article{Hoffman:1953spectrum,
   author = {A. J. Hoffman and H. W. Wielandt},
    title = {{The variation of the spectrum of a normal matrix}},
    volume = {20},
    journal = {Duke Mathematical Journal},
    number = {1},
    publisher = {Duke University Press},
    pages = {37--39},
    year = {1953},
    doi = {10.1215/S0012-7094-53-02004-3},
    URL = {https://doi.org/10.1215/S0012-7094-53-02004-3}
}

@inproceedings{Rahimi:2007features,
    author = {Rahimi, Ali and Recht, Benjamin},
    booktitle = {Advances in Neural Information Processing Systems},
    editor = {J. Platt and D. Koller and Y. Singer and S. Roweis},
    pages = {},
    publisher = {Curran Associates, Inc.},
    title = {Random Features for Large-Scale Kernel Machines},
    volume = {20},
    year = {2007}
}

@inproceedings{Lee:2017qzq,
    author = "Lee, Jaehoon and Bahri, Yasaman and Novak, Roman and Schoenholz, Samuel S. and Pennington, Jeffrey and Sohl-Dickstein, Jascha",
    title = "{Deep Neural Networks as Gaussian Processes}",
    booktitle = "{International Conference on Learning Representations}",
    year = "2018",
    eprint = "1711.00165",
    archivePrefix = "arXiv",
    primaryClass = "stat.ML",
    url = "https://openreview.net/forum?id=B1EA-M-0Z"
}

@book{Neal:1996bayesian,
    author = "Neal, Radford M.",
    title = "{Bayesian Learning for Neural Networks}",
    publisher = "Springer",
    address = "New York",
    series = "Lecture Notes in Statistics",
    volume = "118",
    year = "1996",
    doi = "10.1007/978-1-4612-0745-0"
}

@article{Parisi:1983hm,
    author = "Parisi, Giorgio and Petronzio, Roberto and Rapuano, Federico",
    title = "{A measurement of the string tension near the continuum limit}",
    journal = "Phys. Lett. B",
    volume = "128",
    number = "6",
    pages = "418--420",
    year = "1983",
    doi = "10.1016/0370-2693(83)90930-9"
}

@misc{Robinson:2026nnlf,
    author = "Jejjala, Vishnu and Robinson, Brandon",
    title = "{Neural Lattice Fields, version 0.1.0}",
    year = "2026",
    howpublished = "\url{https://github.com/BrandonJRobinson/Neural-Lattice-Fields/releases/tag/v0.1.0}",
    note = "Released November 12, 2026. Source commit 59081ad9ee6653923e16fc7eb9436c9a3f7235a9"
}

@article{Maiti:2021fpy,
    author = "Maiti, Anindita and Stoner, Keegan and Halverson, James",
    title = "{Symmetry-via-Duality: Invariant Neural Network Densities from Parameter-Space Correlators}",
    eprint = "2106.00694",
    archivePrefix = "arXiv",
    primaryClass = "cs.LG",
    year = "2021"
}

@article{Erbin:2021kqf,
    author = "Erbin, Harold and Lahoche, Vincent and Samary, Dine Ousmane",
    title = "{Nonperturbative renormalization for the neural network-QFT correspondence}",
    eprint = "2108.01403",
    archivePrefix = "arXiv",
    primaryClass = "hep-th",
    journal = "Mach. Learn. Sci. Tech.",
    volume = "3",
    pages = "015027",
    year = "2022",
    doi = "10.1088/2632-2153/ac4f69"
}

@article{Hashimoto:2024aga,
    author = "Hashimoto, Koji and Hirono, Yuji and Maeda, Jun and Totsuka-Yoshinaka, Jojiro",
    title = "{Neural network representation of quantum systems}",
    eprint = "2403.11420",
    archivePrefix = "arXiv",
    primaryClass = "hep-th",
    journal = "Mach. Learn. Sci. Tech.",
    volume = "5",
    pages = "045039",
    year = "2024",
    doi = "10.1088/2632-2153/ad81ac"
}

@article{Halverson:2024axc,
    author = "Halverson, James and Naskar, Joydeep and Tian, Jiahua",
    title = "{Conformal Fields from Neural Networks}",
    eprint = "2409.12222",
    archivePrefix = "arXiv",
    primaryClass = "hep-th",
    journal = "JHEP",
    volume = "10",
    pages = "039",
    year = "2025",
    doi = "10.1007/JHEP10(2025)039"
}

@article{Ferko:2026ukw,
    author = "Ferko, Christian and Jejjala, Vishnu and Robinson, Brandon",
    title = "{A Tale of Two Compact Bosons}",
    eprint = "2608.06376",
    archivePrefix = "arXiv",
    primaryClass = "hep-th",
    month = "8",
    year = "2026"
}

@article{Sen:2026finite,
    author = "Sen, Srimoyee and Vaidya, Varun",
    title = "{Viability of perturbative expansion for quantum field theories on neurons}",
    journal = "Mach. Learn. Sci. Tech.", volume = "7", pages = "035044", year = "2026",
    doi = "10.1088/2632-2153/ae6d7d", eprint = "2508.03810", archivePrefix = "arXiv", primaryClass = "hep-th"
}

@article{Frank:2026phi4,
    author = "Frank, Samuel",
    title = "{Constructive Neural Network Field Theory: $\phi^4_2$ in Finite Volume}",
    year = "2026", eprint = "2610.00453", archivePrefix = "arXiv", primaryClass = "hep-th"
}

@article{Bachtis:2021mrf,
    author = "Bachtis, Dimitrios and Aarts, Gert and Lucini, Biagio",
    title = "{Quantum field-theoretic machine learning}",
    journal = "Phys. Rev. D", volume = "103", pages = "074510", year = "2021",
    doi = "10.1103/PhysRevD.103.074510", eprint = "2102.09449", archivePrefix = "arXiv", primaryClass = "hep-lat"
}

@article{DelDebbio:2021flows,
    author = "Del Debbio, Luigi and Marsh Rossney, Joe and Wilson, Michael",
    title = "{Efficient modeling of trivializing maps for lattice $\phi^4$ theory using normalizing flows: A first look at scalability}",
    journal = "Phys. Rev. D", volume = "104", pages = "094507", year = "2021",
    doi = "10.1103/PhysRevD.104.094507", eprint = "2105.12481", archivePrefix = "arXiv", primaryClass = "hep-lat"
}

@article{Wolff:2003sm,
    author = "Wolff, Ulli",
    title = "{Monte Carlo errors with less errors}",
    journal = "Comput. Phys. Commun.", volume = "156", pages = "143--153", year = "2004",
    doi = "10.1016/S0010-4655(03)00467-3", eprint = "hep-lat/0306017", archivePrefix = "arXiv",
    note = "Erratum: Comput. Phys. Commun. 176 (2007) 383"
}

@article{Abbott:2022qcd,
    author = "Abbott, Ryan and others",
    title = "{Sampling QCD field configurations with gauge-equivariant flow models}",
    journal = "PoS", volume = "LATTICE2022", pages = "036", year = "2023",
    doi = "10.22323/1.430.0036", eprint = "2208.03832", archivePrefix = "arXiv", primaryClass = "hep-lat"
}

@article{Ferko:2025ogz,
    author = "Ferko, Christian and Halverson, James",
    title = "{Quantum mechanics and neural networks}",
    eprint = "2504.05462",
    archivePrefix = "arXiv",
    primaryClass = "hep-th",
    doi = "10.1088/2632-2153/ae3105",
    journal = "Mach. Learn. Sci. Tech.",
    volume = "7",
    number = "1",
    pages = "015002",
    year = "2026"
}

@article{Binder:1981blocks,
    author = "Binder, Kurt",
    title = "{Finite size scaling analysis of Ising model block distribution functions}",
    journal = "Z. Phys. B",
    volume = "43",
    pages = "119--140",
    year = "1981",
    doi = "10.1007/BF01293604"
}

@article{Ageev:2026adsnnft,
    author = "Ageev, Dmitry S. and Ageeva, Yulia A. and Bernakevich, Anna S.",
    title = "{Neural Network Field Theory and the AdS/CFT Correspondence}",
    eprint = "2611.33281",
    archivePrefix = "arXiv",
    primaryClass = "hep-th",
    year = "2026"
}

@article{Ferko:2026gauge,
    author = "Ferko, Christian and Hackett, Daniel C. and Halverson, James",
    title = "{Gauge Fields in Neural Network Field Theory}",
    eprint = "2611.36751",
    archivePrefix = "arXiv",
    primaryClass = "hep-th",
    year = "2026"
}

@article{Huang:2025ipy,
    author = "Huang, Guojun and Zhou, Kai",
    title = "{The neural networks with tensor weights and emergent fermionic Wick rules in the large-width limit}",
    eprint = "2507.05303",
    archivePrefix = "arXiv",
    primaryClass = "hep-th",
    journal = "Phys. Lett. B",
    volume = "873",
    pages = "140146",
    year = "2026",
    doi = "10.1016/j.physletb.2025.140146"
}

@article{Capuozzo:2025ozt,
    author = "Capuozzo, Pietro and Robinson, Brandon and Suzzoni, Benjamin",
    title = "{Conformal Defects in Neural Network Field Theories}",
    eprint = "2512.07946",
    archivePrefix = "arXiv",
    primaryClass = "hep-th",
    journal = "JHEP",
    volume = "05",
    pages = "124",
    year = "2026",
    doi = "10.1007/JHEP05(2026)124"
}

@article{Robinson:2025ybg,
    author = "Robinson, Brandon",
    title = "{Virasoro Symmetry in Neural Network Field Theories}",
    eprint = "2512.24420",
    archivePrefix = "arXiv",
    primaryClass = "hep-th",
    year = "2025"
}

@article{Frank:2026bui,
    author = "Frank, Samuel and Halverson, James",
    title = "{String Theory from Infinite Width Neural Networks}",
    eprint = "2601.06249",
    archivePrefix = "arXiv",
    primaryClass = "hep-th",
    year = "2026"
}

@article{Ageev:2026ofv,
    author = "Ageev, Dmitry S. and Ageeva, Yulia A.",
    title = "{Excited String States and D-branes from Infinite Width Neural Networks}",
    eprint = "2602.10214",
    archivePrefix = "arXiv",
    primaryClass = "hep-th",
    year = "2026"
}

@article{Ferko:2026kkm,
    author = "Ferko, Christian and Frank, Samuel and Halverson, James and Jejjala, Vishnu",
    title = "{Anomalies in Neural Network Field Theory}",
    eprint = "2605.12488",
    archivePrefix = "arXiv",
    primaryClass = "hep-th",
    journal = "JHEP", volume = "10", pages = "143", year = "2026",
    doi = "10.1007/JHEP10(2026)143"
}

@article{Dogra:2026hfa,
    author = "Dogra, Manas and Halverson, James and Naskar, Joydeep",
    title = "{Spinning Conformal Correlators from Neural Networks}",
    eprint = "2608.15001",
    archivePrefix = "arXiv",
    primaryClass = "hep-th",
    year = "2026"
}

@article{Leutheusser:2026icx,
    author = "Leutheusser, Sam and Naskar, Joydeep",
    title = "{Notes on algebraic perspective on neural network conformal theories}",
    eprint = "2609.37074",
    archivePrefix = "arXiv",
    primaryClass = "hep-th",
    year = "2026"
}

@article{Capuozzo:2026lss,
    author = "Capuozzo, Pietro and Robinson, Brandon and Suzzoni, Benjamin",
    title = "{Learning from Duality in Neural Network Field Theories}",
    eprint = "2611.21503",
    archivePrefix = "arXiv",
    primaryClass = "hep-th",
    month = "11",
    year = "2026"
}

@article{Jefferson:2026lattice,
    author = "Jefferson, Ro and Ramakrishnan, Shradha",
    title = "{Deep neural networks as lattice gauge theories}",
    eprint = "2608.19331", archivePrefix = "arXiv", primaryClass = "hep-th", year = "2026"
}

@article{Bauerschmidt:2014torus,
    author = "Bauerschmidt, Roland and Brydges, David C. and Slade, Gordon",
    title = "{Scaling Limits and Critical Behaviour of the 4-Dimensional $n$-Component $|\varphi|^4$ Spin Model}",
    eprint = "1403.7424",
    archivePrefix = "arXiv",
    primaryClass = "math-ph",
    doi = "10.1007/s10955-014-1060-5",
    journal = "J. Stat. Phys.",
    volume = "157",
    pages = "692--742",
    year = "2014"
}

@article{Hogervorst:2011torus,
    author = "Hogervorst, Matthijs and Wolff, Ulli",
    title = "{Finite size scaling and triviality of $\phi^4$ theory on an antiperiodic torus}",
    eprint = "1109.6186",
    archivePrefix = "arXiv",
    primaryClass = "hep-lat",
    doi = "10.1016/j.nuclphysb.2011.10.028",
    journal = "Nucl. Phys. B",
    volume = "855",
    pages = "885--900",
    year = "2012"
}

@article{Siefert:2014broken,
    author = "Siefert, Johannes and Wolff, Ulli",
    title = "{Triviality of $\varphi^4_4$ theory in a finite volume scheme adapted to the broken phase}",
    eprint = "1403.2570",
    archivePrefix = "arXiv",
    primaryClass = "hep-lat",
    doi = "10.1016/j.physletb.2014.04.013",
    journal = "Phys. Lett. B",
    volume = "733",
    pages = "11--14",
    year = "2014"
}

@article{Aizenman:2024corr,
    author = "Aizenman, Michael and Duminil-Copin, Hugo",
    title = "{Corrigendum: Marginal triviality of the scaling limits of critical 4D Ising and $\phi_4^4$ models}",
    doi = "10.4007/annals.2024.199.1.7",
    journal = "Annals Math.", volume = "199", number = "1", pages = "479", year = "2024"
}
\end{document}